\pdfoutput=1
\documentclass[11pt]{article}
\usepackage[a4paper,margin=25mm]{geometry}
\usepackage{mathptmx}
\usepackage[T1]{fontenc}
\usepackage{amsmath,amssymb}
\usepackage{graphicx}
\usepackage{booktabs}
\usepackage{array}
\usepackage{xcolor}\definecolor{mtc}{HTML}{C0397A}\usepackage{bm}\newcommand{\mt}[1]{{\color{mtc}\ifmmode\pmb{#1}\else\bfseries #1\fi}}
\usepackage{siunitx}
\usepackage[numbers,sort&compress]{natbib}
\usepackage{setspace}
\usepackage{caption}
\usepackage{placeins}
\usepackage[hidelinks]{hyperref}
\newcommand{\Cdl}{C_\mathrm{dl}}

\title{Multi-Timescale Thermal Doyle--Fuller--Newman Model of LiFePO$_4$ 4680 Cells for Dynamic Loads from Milliseconds to Hours}
\author{Remus Teodorescu$^{1,*}$, Nicolai A. Weinreich$^{1}$, Muhittin Berke Bilgin$^{1,2}$,\\ Wenzel Prochazka$^{3}$, Franz Pichler$^{4}$\\[4pt]
\small $^1$AAU Energy, Aalborg University, Aalborg, Denmark\\
\small $^2$Department of Artificial Intelligence Engineering, TOBB University of Economics and Technology,\\
\small 06560 Ankara, T\"urkiye\\
\small $^3$NXP Semiconductors Austria GmbH \& Co KG, Gratkorn, Austria\\
\small $^4$Virtual Vehicle Research GmbH, Battery Modeling and Simulation, Inffeldgasse 21A, 8010 Graz, Austria\\
\small $^*$ret@energy.aau.dk}
\date{17 December 2026}

\begin{document}
\maketitle

\begin{abstract}
\noindent Reduced models for battery management are increasingly derived from physics-based reference models, which must then hold over the time scales of a dynamic load. We present a multi-timescale thermal Doyle--Fuller--Newman model (MT-TDFN) of a 15~A\,h LiFePO$_4$/graphite 4680 cell. It adds four elements to a thermal DFN, each the continuum form of a process at or inside the particles rather than a correction fitted to the voltage: the charging of the double layer at both electrodes and of a resistive surface film at the cathode, which keeps the voltage across each double layer continuous through a current step; an exchange current set by the fixed compositions of the two coexisting phases, because the reaction runs at a moving phase boundary; ten populations of cathode particles that the charge passed switches between the charge and discharge branches of the potential and that return to equilibrium by exchanging lithium with each other, with time constants from seconds to hours, carrying the hysteresis, the polarisation that grows less than in proportion to the current and the slow relaxation; and a lithiated shell, a poor conductor that grows inward over each particle and adds resistance toward the end of a sustained discharge. Each element is identified only in the time window it governs, and the whole model is written as one state-space system with the current as input and the voltage and can temperature as outputs. The model is solved by an implicit finite-volume method on 17 control volumes and identified time window by time window on 54~h of pulse, rest and titration data and on discharges at 1C and 2C, the populations by linear least squares. Its root-mean-square (RMS) error is 0.03 to 0.17~m$\Omega$ over the first second after current steps at every state of charge tested, 0.26 to 0.42~m$\Omega$ for the 10~s pulse resistance between 27 and 90~\% state of charge, and 5.7~mV for the recovery 1~h after C/10 titration steps; the delivered charge at 1C and 2C is within 0.5~\% of the measurement. On a 30~min dynamic profile that entered no identification step its voltage error is 13.4~mV RMS, against 19.1~mV for the thermal DFN without these elements, and it ends the following rest within 1~mV. A thermal closure test with the measured voltage shows that the thermal parameters transfer unchanged, so that the can temperature, followed with an RMS error of 0.45~K on the profile, tests the computed heat. The loss of capacity from 1C to 2C is 0.64 against 0.74~A\,h measured, and the recovery in the first minutes after a full discharge remains the largest difference.
\end{abstract}

\paragraph{Highlights}
\begin{itemize}\setlength{\itemsep}{0pt}
\item A thermal DFN model of a commercial LFP 4680 cell that represents a wide range of dynamic phenomena, from 1~ms to hours after current steps.
\item Branch populations of the cathode carry the hysteresis, the sublinear polarisation and the slow relaxation; a resistive shell carries the end of discharge.
\item Validated on pulses and a dynamic profile that were not used in the identification, with the can temperature as a test of the computed heat.
\end{itemize}

\section*{Nomenclature}

\begin{table}[!htb]\centering\footnotesize
\caption{Symbols.}
\label{tab:gloss}
\setlength{\tabcolsep}{2.4pt}\renewcommand{\arraystretch}{1.12}
\begin{tabular}{@{}lll|lll@{}}\toprule
Symbol & Unit & Description & Symbol & Unit & Description\\\midrule
$a_k$ & V & amplitude of population $k$ & $R_s$, $R_{s,r}$ & $\Omega$ & series resistance; part in the roll\\
$a_s$ & m$^{-1}$ & interfacial area per volume & $R_c$ & $\Omega$ & contact resistance outside sensing\\
$A$, $w$, $n$ & V, --, -- & end-of-lithiation drop & $R_\mathrm{int}$ & K\,W$^{-1}$ & thermal resistance roll--can\\
$b$ & -- & branch factor & $t$ & s & time\\
$c_e$ & mol\,m$^{-3}$ & electrolyte concentration & $t_+$ & -- & transference number\\
$c_s$, $\bar c_s$, $c_{se}$ & mol\,m$^{-3}$ & solid: local, mean, surface & $T_r$, $T_c$, $T_\infty$ & K & roll, can, ambient temperature\\
$c_{s,\max}$ & mol\,m$^{-3}$ & maximum solid concentration & $U$, $U_\pm$ & V & electrode potentials\\
$\Cdl$ & F\,m$^{-2}$ & double-layer capacitance & $U_\mathrm{eq}$ & V & cathode equilibrium potential\\
$C_r$, $C_c$ & J\,K$^{-1}$ & heat capacity of roll, can & $V$ & V & terminal voltage\\
$D_e^\mathrm{eff}$ & m$^2$\,s$^{-1}$ & effective electrolyte diffusivity & $x$ & m & coordinate through the stack\\
$D_s$ & m$^2$\,s$^{-1}$ & solid diffusivity & $\alpha$ & -- & transfer coefficient\\
$F$ & C\,mol$^{-1}$ & Faraday constant & $\beta$, $\gamma$ & -- & lithiation branch: slope, end growth\\
$e_j$ & V & shell overpotential components & $\varepsilon_e$, $\varepsilon_s$ & -- & volume fractions\\
$c^*$ & mol\,m$^{-3}$ & reference concentration of $i_0$ & $\eta$, $\eta_\mathrm{sh}$ & V & overpotential; shell overpotential\\
$hA$ & W\,K$^{-1}$ & can--ambient conductance & $\theta$, $\bar\theta$ & -- & cathode stoichiometry: surface, mean\\
$i_0$ & A\,m$^{-2}$ & exchange-current density & $\theta_-$ & -- & anode stoichiometry\\
$I$ & A & current, positive on discharge & $\theta_1$ & -- & end of the GITT range\\
$j^{Li}$, $j_\mathrm{dl}$ & A\,m$^{-3}$ & reaction, double-layer current & $\chi_l$, $\chi_d$ & -- & switching constants (lithiation, delithiation)\\
$k_+$, $k_-$ & -- & reaction rate constants & $\mu$, $\nu$ & -- & shell exponents (stoichiometry, rate)\\
$K$ & -- & number of populations (10) & $\kappa^\mathrm{eff}$ & S\,m$^{-1}$ & effective electrolyte conductivity\\
$m_k$ & -- & branch occupancy of population $k$ & $\kappa_D^\mathrm{eff}$ & A\,m$^{-1}$ & diffusional conductivity\\
$N$ & mol\,m$^{-2}$\,s$^{-1}$ & molar flux at particle surface & $\sigma^\mathrm{eff}$ & S\,m$^{-1}$ & effective solid conductivity\\
$q$ & W\,m$^{-3}$ & heat source & $\tau_k$ & s & relaxation time of population $k$\\
$\bar q$ & mol\,m$^{-4}$ & mean concentration gradient & $\tau_s$ & s & particle diffusion time $r_s^2/(30D_s)$\\
$r$, $r_s$ & m & radial coordinate, particle radius & $\phi_s$, $\phi_e$ & V & solid, electrolyte potential\\
$r_\theta$, $r_1$ & s$^{-1}$ & cathode rate of lithiation; value at 1C & $\theta_n$ & -- & reference stoichiometry of the shell\\
$R$ & J\,mol$^{-1}$\,K$^{-1}$ & gas constant & $\tau_\mathrm{sh}$, $f$ & s, -- & shell time constant; spread\\
$R_\mathrm{sh}$ & V & shell overpotential scale (1C, $\theta_n$) & $\tau_Z$ & s & memory of the lithiation charge\\
$Z$, $Z_c$ & -- & recent lithiation; its scale & $R_f$ & $\Omega$\,m$^2$ & cathode film resistance\\
$v_f$ & V & cathode film voltage & $C_f$ & F\,m$^{-2}$ & cathode film capacitance\\
\bottomrule\end{tabular}
\end{table}

\begin{table}[!htb]\centering\footnotesize
\caption{Abbreviations.}
\label{tab:abbr}
\begin{tabular}{@{}ll|ll@{}}\toprule
Abbreviation & Meaning & Abbreviation & Meaning\\\midrule
BMS & battery management system & GITT & galvanostatic intermittent titration technique\\
CC--CV & constant current, constant voltage & LFP & LiFePO$_4$\\
DFN & Doyle--Fuller--Newman model & MT-TDFN & multi-timescale thermal DFN\\
DL & double layer & PNP & Poisson--Nernst--Planck\\
DRT & distribution of relaxation times & RMS & root mean square\\
EIS & electrochemical impedance spectroscopy & SOC & state of charge\\
 & & TDFN & thermal DFN \cite{Teodorescu2026}\\
\bottomrule\end{tabular}
\end{table}

\clearpage
\section*{Introduction}

Physics-based models of lithium-ion cells are used to evaluate cell formats and operating limits, and increasingly to generate the data from which reduced models for a battery management system (BMS) are trained \cite{Hassanaly2024,Wang2024pinn}. A reduced model can only learn what its reference contains. The current of a vehicle or stationary battery is rarely constant: a drive cycle is a sequence of pulses of both signs lasting from a second to a minute, and a frequency-regulation duty is a sequence of steps around a nearly constant state of charge. The response of the cell to a current step therefore matters over a wide time window, from the first milliseconds to the hours over which the voltage relaxes and the temperature settles. The millisecond end of this window matters to a BMS for three reasons. Its protection compares single voltage samples, typically taken every 10 to 100~ms, with the voltage limits, and the first sample after a current step falls where the voltage is still set by the charging of the interfaces, not by transport. Where impedance is measured on board, the cell is excited at frequencies up to about 1~kHz. And a reduced model trained on a reference whose voltage jumps at a current step inherits that jump at every sample. In a LiFePO$_4$ (LFP) cell the time window includes, besides transport and kinetics, the two-phase transformation of the cathode, which causes a hysteresis: the voltage depends on the history of the current, and the charge and discharge branches lie 10 to 30~mV apart at the same state of charge. The 4680 format, so far modelled for NMC cells under constant current \cite{Tranter2020,Li2023}, holds 15 to 25~A\,h in one can and has a thermal time constant of about a quarter of an hour, so that the electrochemical and thermal responses overlap in time.

\paragraph{Published models.} Published models cover parts of this time window at different levels of detail (Table~\ref{tab:soa}); each was built for its own part of it. At the interface, the Poisson--Nernst--Planck (PNP) description resolves the charged layer at each particle surface, on the scale of nanometres and down to $10^{-10}$~s \cite{Bazant2004}; it has been worked out for model electrodes and is too fine to carry through a cell simulation of hours. Its thin-layer limit keeps the electrolyte electroneutral and adds a double-layer capacitance in parallel with the charge-transfer reaction, which charges through the porous electrode as a transmission line \cite{deLevie1963,Ong1999,Legrand2014}; it has been used mainly for impedance analysis \cite{Laue2021,Wang2024per}, without a phase transformation or heat. The Doyle--Fuller--Newman (DFN) model \cite{Doyle1993,Fuller1994}, with a thermal balance \cite{GuWang2000,Hellwig2011} and a reduced particle profile \cite{Subramanian2005}, describes transport, kinetics and heat; a thermal DFN of the BYD FC4680 LFP cell identified on constant-current discharges is given in \cite{Teodorescu2026}. Without a double layer its voltage jumps at a current step, and without a phase transformation it has neither hysteresis nor slow relaxation. Distributions of particle size reproduce the slow relaxation of single-phase materials \cite{Kirk2021,Kirk2022,Fath2024}, but not a hysteresis. In LFP the hysteresis arises because the particles transform one after another \cite{Dreyer2010}. Foster et al.\ \cite{Foster2025} and Clarke et al.\ \cite{Clarke2026} include families of phase-changing particles, or a continuum of particle states, in the DFN model. Pichler et al.\ \cite{Pichler2026} reformulate the many-particle model in the space of the particle distribution: the particles are grouped into a few classes of similar lithiation whose populations change with time under a non-monotonic particle potential. This gives a smooth, thermodynamically consistent hysteresis with two to four states, where a many-particle model needs tens of particles, and reproduces the main features of the titration and of the rate response of an LFP half cell, including rest voltages that do not vary monotonically with the state of charge. These models derive the hysteresis from the thermodynamics of the material. Their subject is the phase transformation itself; the interface below one second and a commercial cell under dynamic load lie outside their scope. At the other end, equivalent-circuit models for a BMS describe the hysteresis by one state that switches with the charge passed \cite{Plett2004} and the relaxation by resistance--capacitance pairs, fitted to the cell without transport or heat, so that they hold for the loads they were fitted on. The classes were tested on different cells, loads and time windows, and several report qualitative agreement or a fit, so a common error metric cannot be tabulated; Table~\ref{tab:soa} lists instead what each was tested on, and the errors of the thermal DFN of \cite{Teodorescu2026} on the present test are reported beside those of this work in the validation.

Two applications show what the missing elements cost. In the estimation of the state of charge and the balancing of the cells of a string under dynamic currents, the gap between the charge and discharge branches spans a wide range of state of charge on the flat LFP plateau, so an estimator without the hysteresis misreads the history of the current as charge, and cells with different histories appear unbalanced when they are not. In the detection of micro short circuits, a small internal leak appears at rest as a slow voltage drift, the same signature as the relaxation of the cathode over $10^3$ to $10^4$~s; only a model that predicts that relaxation can separate the two from rests of hours instead of days.

\begin{table}[t]\centering\footnotesize
\caption{Published model classes for the dynamic response of LFP cells, and the model of this work. Scale: the smallest length the class resolves. Interface: double-layer capacitance (DL), PNP, resistance--capacitance (RC) pairs, or none. Time window: the time scales the class is built for. Test: comparison with a measured commercial cell under dynamic load.}
\label{tab:soa}
\setlength{\tabcolsep}{2.5pt}
\begin{tabular}{@{}p{3.9cm}p{2.1cm}llllp{1.8cm}@{}}\toprule
Model class & Scale & Interface & Phase transformation & Thermal & Time window & Test\\\midrule
PNP, diffuse-charge dynamics \cite{Bazant2004} & nm (layer at the surface) & PNP & none & none & ns--s & none\\
DFN with double layer \cite{Ong1999,Legrand2014,Laue2021} & electrode, 0.1~mm & DL & none & none & ms--min & impedance\\
DFN with size distribution \cite{Kirk2021,Fath2024} & electrode, 0.1~mm & none & none (single phase) & none & s--h & rests (NMC)\\
Phase-change particles in the DFN \cite{Foster2025,Clarke2026} & electrode, 0.1~mm & none & particle states & none & min--h & qualitative\\
Distribution over lithiation classes \cite{Pichler2026} & electrode (half cell) & none & lithiation classes & none & s--h & titration, 1C--5C\\
Equivalent circuit with hysteresis \cite{Plett2004} & cell (lumped) & RC pairs & one state & optional & s--h & fitted\\
Thermal DFN \cite{Teodorescu2026} & electrode, 0.1~mm & none & none & two-node & min--h & constant current\\
MT-TDFN, this work & electrode, 0.1~mm & DL & ten populations & two-node & ms--h & pulses, dynamic profile\\
\bottomrule\end{tabular}
\end{table}

\paragraph{This work.} No model in Table~\ref{tab:soa} combines the interface, transport, the phase transformation and heat in one set of equations, at a cost that allows long dynamic loads, and has been tested on a commercial large-format LFP cell from milliseconds to hours. This paper presents such a model, a multi-timescale thermal DFN (MT-TDFN), for the BYD FC4680 cell. It adds four elements to a thermal DFN, each describing a physical process at or inside the particles. (i) Charge first accumulates at the particle surfaces before it crosses them: a double-layer capacitance at both electrodes, and at the cathode a resistive surface film between the carbon coating and the particles, keep the voltage across each double layer continuous through a current step; the resistance and the time constant of the film are read from one group of relaxation times of the measured impedance and are not adjusted to the voltage. (ii) In a two-phase electrode lithium crosses the surface at a boundary between phases of fixed composition, so the exchange current is evaluated at a fixed composition rather than at the local mean. (iii) The particles do not transform together: as charge passes they switch, population by population, onto the charge or discharge branch of the potential, and at rest they return to equilibrium by exchanging lithium through the electrolyte, slowly for large or poorly connected particles; ten populations with relaxation times from one second to several hours carry the hysteresis, the polarisation that grows less than in proportion to the current and the slow relaxation. (iv) During a sustained discharge the lithium-rich phase grows inward from the particle surface, and lithium must cross this poorly conducting shell, whose resistance rises as the core vanishes. Each element has a limit in which it reduces to a known model, acts in its own time window and is identified only on that window, so the four are not free terms that absorb each other's errors. The populations are a reduced form of the particle-state models above, with one state per population, and contain the one-state hysteresis of equivalent circuits as a special case. The heat is referred to the measured equilibrium potential, so that the can temperature tests the computed voltage.

The main features of the model are therefore: one set of equations from 1~ms to hours; the current as the only electrical input, and the voltage and the can temperature as outputs; a memory of the past current held in the population and shell states; and a parameter set in which each group belongs to one time window of the test. The paper contributes:
\begin{enumerate}
\item the MT-TDFN model, with all its equations in one table and its numerical solution by a finite-volume method;
\item a pulse, relaxation, impedance, titration and dynamic-profile test of the 15~A\,h FC4680 cell, logged every 1~ms during the pulses and the dynamic profile;
\item the identification of the parameters time window by time window, the populations by linear least squares;
\item a validation on a 30~min dynamic profile and on pulses that entered no identification step, a comparison of the can temperature during constant-current discharges at 1C and 2C, and an evaluation of the agreement against the uncertainty of the test.
\end{enumerate}

\section*{The MT-TDFN model}

\subsection*{Structure and assumptions}
\begin{figure}[t]\centering
\includegraphics[width=\textwidth]{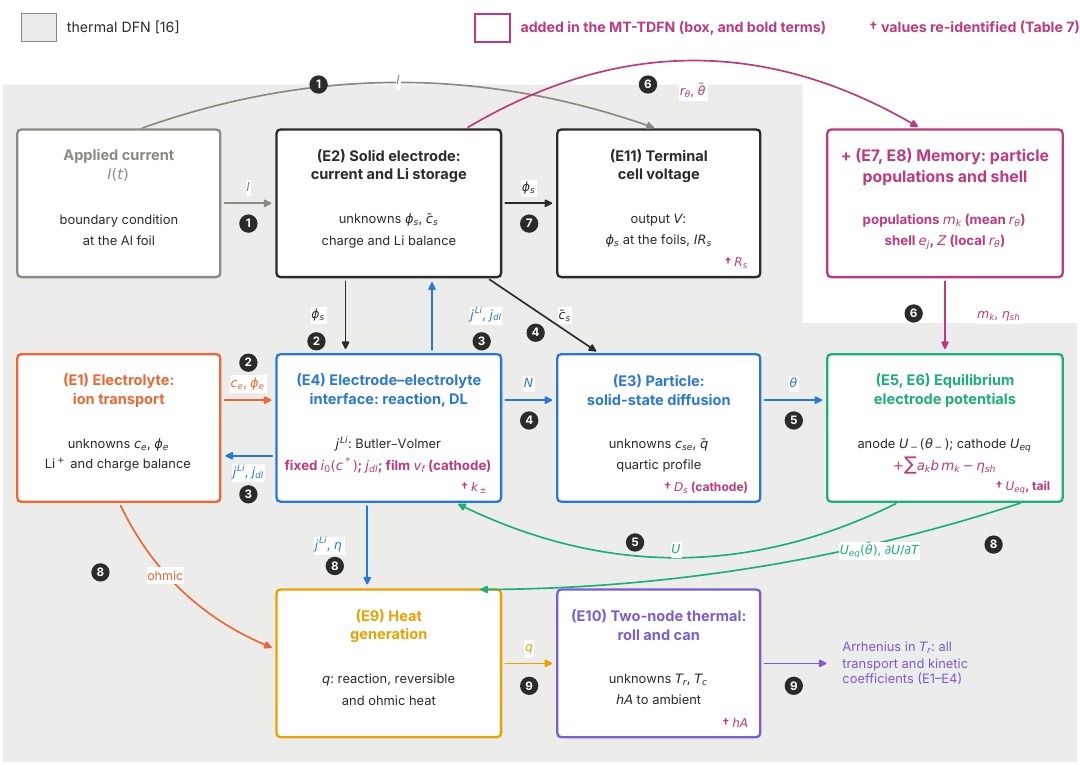}
\caption{Coupling of the equations of Table~\ref{tab:eq}. Boxes are the equations and their unknowns, arrows the quantities passed between them, and the numbers the steps described in the text. The shaded area is the thermal DFN of \cite{Teodorescu2026}; the memory box and the bold terms in colour are added in the MT-TDFN, and $\dagger$ marks equations of \cite{Teodorescu2026} whose parameter values are re-identified here.}
\label{fig:couple}
\end{figure}

This section first states the structure of the model and its assumptions and collects all equations in one table (Table~\ref{tab:eq}), with their coupling in Figure~\ref{fig:couple}. It then writes the discretised model in a compact form, describes each added element with the phenomenon it represents and the limits in which it reduces to a known model, and ends with the thermal balance and the numerical solution.

\begin{figure}[t]\centering
\includegraphics[width=\textwidth]{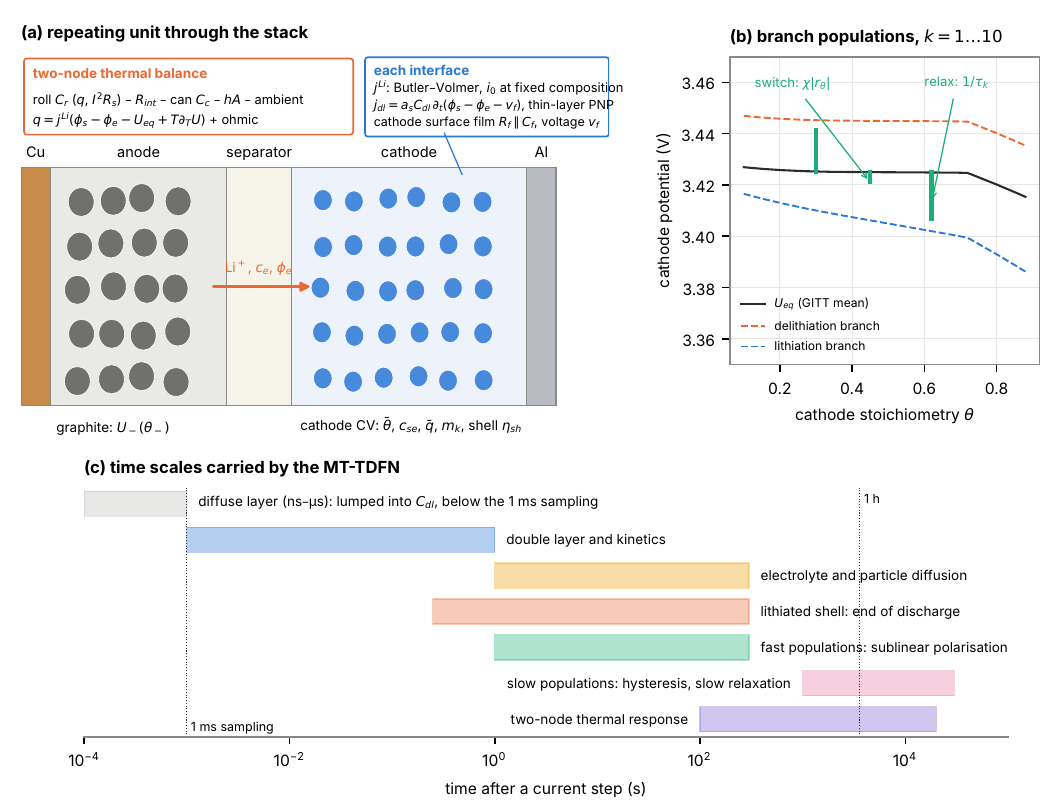}
\caption{The MT-TDFN. (a) The repeating unit through the stack, with the interfacial reaction and double layer at every particle surface and the two-node thermal balance. (b) The branch populations of the cathode: each population $k$ has an occupancy $m_k$ between the delithiation ($+1$) and lithiation ($-1$) branches, is switched toward the branch of the current at the rate $\chi|r_\theta|$ and relaxes to equilibrium with its time constant $\tau_k$; the cathode potential is $U_\mathrm{eq}+\sum_ka_kb\,m_k$ (schematic branch widths). (c) The time scales after a current step that each element carries.}
\label{fig:model}
\end{figure}

The model describes the cell on time scales from milliseconds to hours with one set of equations, collected in Table~\ref{tab:eq}. Its core is a thermal DFN model \cite{GuWang2000,Teodorescu2026}: porous-electrode transport and Butler--Volmer kinetics through one repeating unit of the wound electrode, from the centreline of the copper foil to that of the aluminium foil, a quartic particle profile \cite{Subramanian2005}, and a two-node heat balance of roll and can. Four elements are added (Figure~\ref{fig:model}; bold terms in Table~\ref{tab:eq}). A double layer at both electrodes keeps the voltage across it continuous through a current step (the current $j_\mathrm{dl}$ of E4 in the charge balances E1 and E2); at the cathode a resistive surface film with its own capacitance lies in series with it ($v_f$ in E4). An exchange current that does not depend on the local composition represents the reaction at the moving phase boundary of a two-phase electrode ($i_0$ evaluated at a fixed $c^*$ in E4). Ten branch populations of the cathode carry the hysteresis between charge and discharge and the polarisation that builds and relaxes over seconds to hours (E7, entering the cathode potential E6). A resistive lithiated shell in the cathode particles adds the polarisation that grows toward the end of a sustained discharge (E8, entering E6 as $-\eta_\mathrm{sh}$). Parameters not identified in this work are those of \cite{Teodorescu2026}.

The model rests on the following assumptions.
\begin{itemize}\setlength{\itemsep}{0pt}
\item The roll is represented by one repeating unit through the stack; the winding, the tabs and the variation along the height are not resolved.
\item The electrolyte is electroneutral; the double layer is a constant capacitance per unit interfacial area in each electrode.
\item The particles of each electrode are spheres of one radius, with a quartic concentration profile; the kinetics are symmetric Butler--Volmer.
\item The two-phase transformation of the cathode acts only through its potential: the populations shift the cathode potential uniformly through the electrode and change neither transport nor particle diffusion.
\item The relaxation times of the populations are fixed on a logarithmic grid, and their amplitudes do not depend on temperature.
\item The reaction heat is referred to the equilibrium potential at the particle mean concentration, so the energy dissipated on the branches and in the shell appears as heat.
\item Roll and can are two nodes of uniform temperature; transport and kinetic coefficients follow an Arrhenius law in the roll temperature; the heat of the series resistance is released in the roll.
\end{itemize}

\begin{table}[!htb]\centering\small
\caption{Equations of the MT-TDFN model. $x$ runs through the repeating unit, $r$ through a particle; $\theta=c_{se}/c_{s,\max}$ and $\bar\theta=\bar c_s/c_{s,\max}$ are the surface and mean stoichiometries of the cathode, $r_\theta$ the rate of change of $\bar\theta$ (positive on discharge), averaged over the cathode in (E7) and local in (E8); $c^*$ is a fixed concentration in the middle of the stoichiometry range of each electrode. Terms in bold colour are added to the thermal DFN of \cite{Teodorescu2026}: the double layer ($j_\mathrm{dl}$ in E1, E2 and E4) with the surface film of the cathode ($v_f$ in E4), the exchange current at a fixed composition $c^*$ (E4), the branch populations (E6, E7) and the resistive lithiated shell (E6, E8). Boundary conditions: no flux of lithium through the foils, no electrolyte current into the foils, the applied current through the aluminium foil, and continuity of all fluxes at the electrode--separator interfaces.}
\label{tab:eq}
\renewcommand{\arraystretch}{1.55}
\setlength{\tabcolsep}{4pt}\begin{tabular}{@{}p{0.8cm}p{2.5cm}p{11.9cm}@{}}\toprule
No. & Element & Equations\\\midrule
(E1) & Electrolyte & $\displaystyle \frac{\partial(\varepsilon_e c_e)}{\partial t}=\frac{\partial}{\partial x}\Big(D_e^\mathrm{eff}\frac{\partial c_e}{\partial x}\Big)+\frac{1-t_+}{F}j^{Li}$,\quad $\displaystyle \frac{\partial}{\partial x}\Big(\kappa^\mathrm{eff}\frac{\partial \phi_e}{\partial x}+\kappa_D^\mathrm{eff}\frac{\partial \ln c_e}{\partial x}\Big)+j^{Li}\mt{+j_\mathrm{dl}}=0$\\[7pt]
(E2) & Solid & $\displaystyle \frac{\partial}{\partial x}\Big(\sigma^\mathrm{eff}\frac{\partial \phi_s}{\partial x}\Big)-j^{Li}\mt{-j_\mathrm{dl}}=0$,\quad $\displaystyle \frac{\partial(\varepsilon_s\bar c_s)}{\partial t}=-\frac{j^{Li}}{F}$\\[7pt]
(E3) & Particle (quartic) & $\displaystyle \frac{\mathrm{d}\bar q}{\mathrm{d}t}=-\frac{30D_s}{r_s^2}\bar q-\frac{45}{2}\frac{N}{r_s^2}$,\quad $\displaystyle \frac{35D_s}{r_s}(c_{se}-\bar c_s)-8D_s\bar q=-N$,\quad $N=j^{Li}/(a_sF)$, $a_s=3\varepsilon_s/r_s$\\[7pt]
(E4) & Interface: reaction, \mt{double layer} and \mt{cathode surface film} & $\displaystyle j^{Li}=a_s i_0\Big[\exp\Big(\frac{\alpha F\eta}{RT}\Big)-\exp\Big(-\frac{\alpha F\eta}{RT}\Big)\Big]$,\quad $i_0=k\,c_e^{1/2}\big[\mt{c^{\ast}}(c_{s,\max}-\mt{c^{\ast}})\big]^{1/2}$,\quad $\eta=\phi_s-\phi_e-U\mt{-v_f}$,\quad $\displaystyle \mt{j_\mathrm{dl}=a_s\Cdl\frac{\partial(\phi_s-\phi_e-v_f)}{\partial t}}$,\quad $\displaystyle \mt{C_f\frac{\partial v_f}{\partial t}+\frac{v_f}{R_f}=\frac{j^{Li}+j_\mathrm{dl}}{a_s}}$, $v_f=0$ in the anode\\[7pt]
(E5) & Anode potential & $U=U_-(\theta_-)$ \cite{Teodorescu2026}\\[7pt]
(E6) & Cathode potential, with \mt{branch and shell terms} & $\displaystyle U=U_+(\theta)=U_\mathrm{eq}(\theta)\mt{+\sum_{k=1}^{K}a_k\,b(\theta,m_k)\,m_k-\eta_\mathrm{sh}}$,\quad {\color{mtc}$\pmb{b=1}$ for $\pmb{m_k\ge0}$,\quad $\pmb{b=1+\beta(\theta-1/2)+\gamma x^2}$ for $\pmb{m_k<0}$, $\pmb{x=\max\big(0,(\theta-\theta_1)/(1-\theta_1)\big)}$};\quad beyond $\theta_1$: $U_\mathrm{eq}-A\big((\theta-\theta_1)/w\big)^n$\\[7pt]
(E7) & \leavevmode{\color{mtc}\bfseries Branch populations} & \leavevmode\color{mtc}$\pmb{\displaystyle \frac{\mathrm{d}m_k}{\mathrm{d}t}=\chi\,|r_\theta|\,\big(-\mathrm{sgn}\,r_\theta-m_k\big)-\frac{m_k}{\tau_k}}$,\quad $\pmb{k=1\ldots K}$,\quad $\pmb{\tau_k=1,3,10,\ldots,3\times10^4}$~s,\quad $\pmb{\chi=\chi_l}$ for $\pmb{r_\theta>0}$, $\pmb{\chi_d}$ for $\pmb{r_\theta<0}$\\[7pt]
(E8) & \leavevmode{\color{mtc}\bfseries Resistive lithiated shell} & \leavevmode\color{mtc}$\pmb{\displaystyle \eta_\mathrm{sh}=\sum_{j=1}^{3}e_j}$,\quad $\pmb{\displaystyle \frac{\mathrm{d}e_j}{\mathrm{d}t}=\frac{1}{\tau_j}\Big(\frac{R_\mathrm{sh}}{3}\Big(\frac{\bar\theta}{\theta_n}\Big)^{\mu}\Big(\frac{r_\theta^+}{r_1}\Big)^{\nu}\big(1-e^{-Z^+/Z_c}\big)-e_j\Big)}$,\quad $\pmb{\tau_j=\tau_\mathrm{sh}/f,\ \tau_\mathrm{sh},\ f\,\tau_\mathrm{sh}}$,\quad $\pmb{\displaystyle\frac{\mathrm{d}Z}{\mathrm{d}t}=r_\theta-\frac{Z}{\tau_Z}}$,\quad $\pmb{x^{+}=\max(x,0)}$\\[7pt]
(E9) & Heat & $\displaystyle q=j^{Li}\Big(\phi_s-\phi_e-U_\mathrm{eq}(\bar\theta)+T\frac{\partial U}{\partial T}\Big)+\sigma^\mathrm{eff}\Big(\frac{\partial\phi_s}{\partial x}\Big)^2+\kappa^\mathrm{eff}\Big(\frac{\partial\phi_e}{\partial x}\Big)^2+\kappa_D^\mathrm{eff}\frac{\partial\ln c_e}{\partial x}\frac{\partial\phi_e}{\partial x}$\\[7pt]
(E10) & Two-node thermal & $\displaystyle C_r\frac{\mathrm{d}T_r}{\mathrm{d}t}=\int_\mathrm{roll}q\,\mathrm{d}V+I^2R_{s,r}-\frac{T_r-T_c}{R_\mathrm{int}}$,\quad $\displaystyle C_c\frac{\mathrm{d}T_c}{\mathrm{d}t}=\frac{T_r-T_c}{R_\mathrm{int}}+I^2R_c-hA(T_c-T_\infty)$, $R_c$ contact heat outside the voltage sensing\\[7pt]
(E11) & Terminal & $V=\phi_s(x_\mathrm{Al})-\phi_s(x_\mathrm{Cu})-IR_s$, with $R_{s,r}$ the part of $R_s$ inside the roll; coefficients Arrhenius in $T_r$\\[7pt]
\bottomrule\end{tabular}
\end{table}

The equations of Table~\ref{tab:eq} exchange a small number of quantities. Figure~\ref{fig:couple} shows which equation passes which quantity to which, and can be read in nine steps:
\begin{enumerate}\itemsep0pt
\item The applied current enters the solid (E2) at the aluminium foil; it also sets the series drop at the terminal (E11).
\item The solid and the electrolyte (E1, E2) pass the potentials $\phi_s$, $\phi_e$ and the electrolyte concentration $c_e$ to the interface (E4).
\item The interface turns the overpotential into the reaction current $j^{Li}$ and the double-layer current $j_\mathrm{dl}$, which it returns to E1 and E2; at the cathode both pass through the surface film, whose voltage $v_f$ is subtracted from the overpotential.
\item The reaction flux $N$ and the mean concentration $\bar c_s$ from E2 drive the particle (E3), which returns the surface stoichiometry $\theta$.
\item The stoichiometry sets the electrode potentials (E5, E6), which return $U$ to the overpotential of E4. This closes the electrochemical loop.
\item The rate and level of lithiation of the cathode, $r_\theta$ and $\bar\theta$ from E2, drive the populations and the shell (E7, E8), whose terms are added to the cathode potential (E6). They are the only states that remember the past current.
\item The terminal voltage (E11) is the difference of the solid potentials at the two foils minus the series drop.
\item The heat (E9) is collected from the reaction current and overpotential of E4, the ohmic losses of E1 and E2, and the equilibrium potential at the mean stoichiometry with its temperature coefficient.
\item The two-node balance (E10) turns the heat into the roll and can temperatures, and the roll temperature sets the transport and kinetic coefficients of E1 to E4.
\end{enumerate}
The steps give the direction of each dependence, not an order of computation: all equations are solved together within each time step (Numerical solution), so the loops of steps 3, 5, 6 and 9 close within the step.

\subsection*{Compact form}
After discretisation (Numerical solution) the equations of Table~\ref{tab:eq} form one differential--algebraic system,
\begin{equation}\label{eq:compact}
\mathbf{M}\,\dot{\mathbf{w}}=\mathbf{L}(T_r)\,\mathbf{w}+\mathbf{n}(\mathbf{w},\mathbf{u};\boldsymbol{\Theta})+\mathbf{B}\,\mathbf{u},\qquad
\mathbf{y}=\mathbf{C}\,\mathbf{w}+\mathbf{D}\,\mathbf{u},\qquad
\mathbf{u}=\begin{bmatrix}I\\T_\infty\end{bmatrix},\quad
\mathbf{y}=\begin{bmatrix}V\\T_c\end{bmatrix},
\end{equation}
in which the state vector stacks five blocks,
\begin{equation}\label{eq:state}
\mathbf{w}=\big[\,\mathbf{w}_\mathrm{T}^\top\ \ \mathbf{v}_f^\top\ \ \mathbf{m}^\top\ \ \mathbf{e}^\top\ \ \mathbf{z}^\top\,\big]^\top\in\mathbb{R}^{N},\qquad N=188 .
\end{equation}
The block $\mathbf{w}_\mathrm{T}\in\mathbb{R}^{98}$ holds the unknowns of the thermal DFN: the values of $c_e$, $\phi_e$, $\phi_s$, $\bar c_s$, $c_{se}$, $\bar q$ and $T$ on the grid of the repeating unit (97 values) and the can temperature $T_c$. The other four blocks are added in this work and have one entry per cathode control volume and state: the film voltages $\mathbf{v}_f\in\mathbb{R}^{6}$, the occupancies $\mathbf{m}\in\mathbb{R}^{60}$ of the $K=10$ populations, the shell components $\mathbf{e}\in\mathbb{R}^{18}$ and the lithiation memory $\mathbf{z}\in\mathbb{R}^{6}$, which holds the values of $Z$. The implementation carries six further auxiliary unknowns, which are not part of the model. The matrices $\mathbf{M},\mathbf{L}\in\mathbb{R}^{N\times N}$, $\mathbf{B}\in\mathbb{R}^{N\times 2}$, $\mathbf{C}\in\mathbb{R}^{2\times N}$ and $\mathbf{D}=\mathrm{diag}(-R_s,0)\in\mathbb{R}^{2\times 2}$ are constant, except that $\mathbf{L}$ depends on the roll temperature $T_r$, and $\mathbf{n}:\mathbb{R}^{N}\times\mathbb{R}^{2}\to\mathbb{R}^{N}$ is a vector function. The current and the ambient temperature enter only through $\mathbf{B}$; $\mathbf{C}$ and $\mathbf{D}$ select the voltage between the foils and the can temperature. With the blocks ordered as in Eq.~\ref{eq:state}, the matrices are
\begin{equation}\label{eq:blocks}
\begin{aligned}
\mathbf{M}&=\begin{bmatrix}\mathbf{M}_\mathrm{T}&\mathbf{M}_{\mathrm{T}f}&\mathbf{0}\\ \mathbf{M}_{f\mathrm{T}}&(C_f+C_{\mathrm{dl},+})\,\mathbf{I}_{6}&\mathbf{0}\\ \mathbf{0}&\mathbf{0}&\mathbf{I}_{84}\end{bmatrix},\\[4pt]
\mathbf{L}&=\mathrm{blkdiag}\Big(\mathbf{L}_\mathrm{T}(T_r),\ -\frac{1}{R_f}\mathbf{I}_{6},\ -\mathbf{I}_{6}\otimes\mathbf{T}_m^{-1},\ -\mathbf{I}_{6}\otimes\mathbf{T}_e^{-1},\ -\frac{1}{\tau_Z}\mathbf{I}_{6}\Big),
\end{aligned}
\end{equation}
with $\mathbf{T}_m=\mathrm{diag}(\tau_1,\ldots,\tau_K)$ and $\mathbf{T}_e=\mathrm{diag}(\tau_\mathrm{sh}/f,\ \tau_\mathrm{sh},\ f\,\tau_\mathrm{sh})$. The parameters enter as follows.
\begin{itemize}\setlength{\itemsep}{0pt}
\item The matrix $\mathbf{M}$ holds the capacities. Its block $\mathbf{M}_\mathrm{T}$ contains the volume fractions of the lithium balances, the heat capacities $C_r$ and $C_c$, and the added double-layer capacitances $a_s\Cdl$ on the rows of the charge balances; the rows of $c_{se}$ and of the potentials in the foils and the separator are zero. The blocks $\mathbf{M}_{\mathrm{T}f}$ and $\mathbf{M}_{f\mathrm{T}}$ contain the entries $\mp a_s C_{\mathrm{dl},+}$ and $\mp C_{\mathrm{dl},+}$ by which the double layer of the cathode couples the charge balances and the film voltages (E4). The double layer turns the electrode potentials from algebraic into differential unknowns, which is why the voltage across each double layer is continuous through a current step.
\item The matrix $\mathbf{L}(T_r)$ holds the linear transport and relaxation. Its block $\mathbf{L}_\mathrm{T}$ is assembled from the electrolyte diffusion, ionic and electronic conductance matrices, the particle matrix of E3 and the thermal conductances $1/R_\mathrm{int}$ and $hA$; its transport entries follow an Arrhenius law in $T_r$. The remaining blocks are the conductance of the film and the relaxation rates of the populations, of the shell and of the lithiation memory, which do not depend on temperature.
\item The vector function $\mathbf{n}$ holds all the nonlinearity: the Butler--Volmer current, the equilibrium potentials, the switching of the populations, the shell drive and the heat. The added part is low-dimensional. With $r_\theta=\mathbf{h}^\top\mathbf{j}$ a fixed linear functional of the reaction currents $\mathbf{j}\in\mathbb{R}^{6}$ of the cathode, the occupancies $\mathbf{m}_i\in\mathbb{R}^{K}$ of each cathode volume $i$ are bilinear,
$\dot{\mathbf{m}}_i=-\big(\chi|r_\theta|\,\mathbf{I}_K+\mathbf{T}_m^{-1}\big)\mathbf{m}_i-\chi\,r_\theta\,\mathbf{1}_K$,
and enter the cathode potential as $\mathbf{a}^\top\mathbf{B}_b(\theta,\mathbf{m}_i)\,\mathbf{m}_i-\mathbf{1}_3^\top\mathbf{e}_i$, with $\mathbf{a}=[a_1\ \cdots\ a_K]^\top$, $\mathbf{B}_b\in\mathbb{R}^{K\times K}$ the diagonal matrix of branch factors $b$ and $\mathbf{e}_i\in\mathbb{R}^{3}$ the shell components of the volume.
\end{itemize}
The parameter vector is stacked in the same way, $\boldsymbol{\Theta}=\big[\,\boldsymbol{\Theta}_\mathrm{T}^\top\ \ \boldsymbol{\Theta}_\mathrm{if}^\top\ \ \boldsymbol{\Theta}_\mathrm{pop}^\top\ \ \boldsymbol{\Theta}_\mathrm{sh}^\top\,\big]^\top$: the parameters of the thermal DFN of \cite{Teodorescu2026}; of the interface ($\Cdl$ of each electrode, $k$, $c^*$, $R_f$, $C_f$); of the populations ($\mathbf{a}$, $\chi_l$, $\chi_d$, $\beta$, $\gamma$); and of the shell ($R_\mathrm{sh}$, $\mu$, $\nu$, $\tau_\mathrm{sh}$, $f$, $Z_c$, $\tau_Z$, $\theta_n$). The residual $\mathbf{M}\dot{\mathbf{w}}-\mathbf{L}\mathbf{w}-\mathbf{n}-\mathbf{B}\mathbf{u}$ is the form in which the model can be imposed as the physics loss of a surrogate, with each parameter group checked against the time window it was identified on.

\subsection*{The interface: double layer, surface film and exchange current}
At each interface the capacitive current $j_\mathrm{dl}$ (E4) is added to both charge balances (E1, E2), following Legrand et al.\ \cite{Legrand2014}, so that the double layer charges through the porous electrode as a transmission line \cite{Newman2004}. It moves charge, not lithium, so the lithium balances and the heat source are unchanged, and the voltage across the double layer is continuous through a current step; the terminal voltage changes at the step only by the ohmic drop of the cell, in the series resistance (E11) and in the electrolyte and solid phases. Further terms in the species balance would arise only with specific adsorption of ions \cite{Kupper2017}. The transmission-line response of such a porous electrode, with the double layer at its high-frequency end, has been analysed on symmetric cells \cite{Ogihara2012,Landesfeind2016,Malifarge2017}. The interfacial voltage cannot change instantaneously, so at a current step the current is at first carried entirely by the double layer and passes to the reaction with the time constant $R_{ct}\Cdl$. Each electrode has its own capacitance per unit interfacial area. The full Poisson--Nernst--Planck description could be solved instead, but it adds nothing that this test can observe. At the salt concentration of the electrolyte, 1~mol\,L$^{-1}$, the Debye length is below 0.3~nm and the diffuse layer charges in nanoseconds to microseconds; resolving it would need a sub-nanometre grid at the surface of every particle, while on time scales above about 10~\textmu s its effect reduces to the capacitance of the thin-layer limit \cite{Bazant2004}. With the first sample 1~ms after a current step, the capacitance is all that can be identified. The time window it governs is set by the charge-transfer time $R_{ct}\Cdl$ of each interface, with $R_{ct}=RT/(Fi_0)$, and by the transmission-line time $a_s\Cdl L^2(1/\kappa^\mathrm{eff}+1/\sigma^\mathrm{eff})$ of each electrode; which dominates depends on $i_0$, so $\Cdl$ and $i_0$ are identified together.

\paragraph{Surface film of the cathode.} Two double layers give two groups of relaxation times below 1~s. The measured impedance shows a third group, near 10~ms, at every state of charge (Lab results). It is represented by a film resistance $R_f$ in parallel with a film capacitance $C_f$, in series with the double layer and the reaction at the particle surface (E4): the reaction and double-layer currents pass through the film, and the film voltage $v_f$, one further unknown per control volume, is subtracted from the overpotential. A film of this kind responds as one resistance--capacitance pair with the time constant $\tau_f=R_fC_f$; for $R_f\to0$ the element vanishes and the interface is that of a DFN with a double layer \cite{Legrand2014}. The film is placed on the cathode; the reasons for this placement and the two values are given with the data.

\paragraph{Exchange current at a fixed composition.} In the usual form the exchange current depends on the surface concentration as $[c_{se}(c_{s,\max}-c_{se})]^{1/2}$, so that it falls toward zero near the ends of the stoichiometry range. In a two-phase electrode the reaction takes place at the boundary between a lithium-poor and a lithium-rich phase, whose compositions do not change with the state of charge \cite{Foster2025}, and graphite is also largely in two-phase stages. An exchange current derived from the activities of the reacting species leads to the same result \cite{Bazant2013,Pichler2018,Reddy2019}. In the form of Pichler, $i_0(\xi)=k\exp\{\tfrac{F}{RT}[(\xi-\alpha)U(\xi)-\int_0^{\xi}U\,\mathrm{d}x]\}$ with the lithiation $\xi$ and the equilibrium potential $U$, so that $\mathrm{d}\ln i_0/\mathrm{d}\xi=\tfrac{F}{RT}(\xi-\alpha)\,\mathrm{d}U/\mathrm{d}\xi$. This vanishes where the equilibrium potential is flat: on a two-phase plateau the exchange current does not depend on the composition. The distribution model of \cite{Pichler2026} likewise uses a constant exchange current density. Where the potential slopes, between the stages of graphite and at the ends of the range, the exchange current does depend on the composition; the present model neglects this. In the MT-TDFN the composition factor of $i_0$ is therefore evaluated at a fixed concentration $c^*$ (E4), so that the charge-transfer resistance does not change with the state of charge; the measured small-signal impedance between 1 and 91~Hz changes by 4~\% or less from 90 to 10~\% SOC (Table~\ref{tab:fastsoc}). The values, $c^*/c_{s,\max}=0.420$ in the anode and 0.561 in the cathode, were set when the kinetics were first identified on the pulses at 51~\% SOC and have been kept since; on the equilibrium scale of the present parameter set they correspond to about 47~\% SOC for the anode and 44~\% for the cathode. They do not select a special state of charge. The rate constants are identified with them, and anywhere between 0.42 and 0.56 of $c_{s,\max}$ the factor $[c^*(c_{s,\max}-c^*)]^{1/2}$ changes by about 1~\%, which the rate constant absorbs.

\subsection*{The phase transformation: branch populations}
LiFePO$_4$ stores lithium by a transformation between a lithium-poor and a lithium-rich phase. An electrode made of many particles does not transform uniformly: at any time some particles transform while others wait, and a particle that has transformed sits on the branch of the potential belonging to the direction it was driven \cite{Dreyer2010}. This is the origin of the hysteresis between charge and discharge, of the polarisation that grows while a current persists, and of the slow relaxation when it stops. The MT-TDFN represents the cathode of each control volume as $K$ populations of particles. Population $k$ is described by its branch occupancy $m_k\in[-1,1]$: $-1$ when all its particles sit on the lithiation (discharge) branch, $+1$ on the delithiation branch, 0 at equilibrium. Two processes act on it (E7 in Table~\ref{tab:eq}). The current switches it toward the branch of its direction at a rate $\chi|r_\theta|$, so that a population switches after a change of stoichiometry of about $1/\chi$, whatever the rate. The switching constant may differ between lithiation ($\chi_l$, discharge) and delithiation ($\chi_d$, charge), because the lithium-rich and lithium-poor phases nucleate and grow differently \cite{Dreyer2010}. Exchange of lithium between the particles, through the electrolyte, returns it to equilibrium with its own time constant $\tau_k$. The populations differ only in $\tau_k$, which carries the spread of particle size, contact and coating that the electrode contains. Their branches add to the equilibrium potential with amplitudes $a_k$ (E6). The delithiation branch has the same amplitude at every stoichiometry. The lithiation branch grows linearly with the stoichiometry, with slope $\beta$, and steeply beyond $\theta_1$, the end of the GITT range, with the coefficient $\gamma$: as the lithium-poor phase is exhausted, the remaining transformation is driven harder, so that the branch is wider near the end of discharge.

The element has three limits. A single population with $\tau\to\infty$ is the rate-independent one-state hysteresis used in equivalent-circuit models of LFP cells \cite{Plett2004}: it switches by charge passed and holds its branch at rest. A population with $\chi|r_\theta|\tau_k\ll1$ is linear in the current and behaves as a resistance--capacitance pair with resistance $a_k b\,\chi\,\tau_k r_1/I_{1C}$ and time constant $\tau_k$, with $r_1$ the value of $r_\theta$ at 1C, the shape of the resistive-reactant and shell polarisation of LFP particles \cite{Srinivasan2004,Safari2011}. In between, a population saturates when its switching rate exceeds its relaxation rate, $\chi|r_\theta|\tau_k>1$, which gives the steady-state occupancy $|m_k|=\chi|r_\theta|\tau_k/(1+\chi|r_\theta|\tau_k)$. Slow populations therefore saturate already at C/10 and carry the hysteresis and the hour-long relaxation of a GITT step; fast populations saturate only at high rate, which makes the polarisation of a pulse grow less than in proportion to the current; and a population keeps the sign of its last current, which makes the response to a pulse depend on the history. The element dissipates: the reaction heat uses $U_\mathrm{eq}$ at the mean concentration, so the energy lost on the branches appears as heat; referring the reaction heat to the mean concentration includes the heat of mixing \cite{Bernardi1985}.

The relaxation times are fixed on a logarithmic grid, two per decade from 1~s to $3\times10^4$~s ($K=10$). The amplitudes $a_k$, the switching constants $\chi_l$ and $\chi_d$ and the coefficients $\beta$ and $\gamma$ of the lithiation branch are the parameters of the element. The populations are driven by the mean rate $r_\theta$ of the whole cathode, so they describe the particle ensemble of the electrode and shift its potential uniformly through the thickness. $U_\mathrm{eq}(\theta)$ is built from a test of this cell by the galvanostatic intermittent titration technique (GITT) at C/10, described in the Experimental section: at each GITT point the voltage after 1~h of rest is taken as the open-circuit voltage of its branch, the equilibrium cell voltage as the mean of the charge and discharge branches, and, with the charge removed from full mapped to the stoichiometries of the two electrodes, $U_\mathrm{eq}(\theta)=U_\mathrm{cell}+U_-(\theta_-)$. Beyond the last GITT point ($\theta_1=0.893$, 4~\% SOC) the end-of-lithiation drop continues the curve, with $n=2.58$ from \cite{Teodorescu2026}.

\subsection*{The end of discharge: a resistive lithiated shell}
During a sustained discharge the lithium-rich phase grows from the surface of each LiFePO$_4$ particle inward, and lithium reaches the shrinking lithium-poor core through the growing lithiated shell, which is a poor conductor of ions and electrons \cite{Srinivasan2004,Safari2011}. The resistance of the shell rises steeply as the core vanishes. Its signature in a discharge is a voltage that falls earlier and more steeply at higher rate over the last part of the discharge and recovers quickly after the cut-off (Lab results). The MT-TDFN carries this by a shell overpotential $\eta_\mathrm{sh}$ subtracted from the cathode potential (E6, E8). Its steady value grows with the mean stoichiometry as $(\bar\theta/\theta_n)^\mu$, acts only under lithiation, and grows with the local rate as $(r_\theta^+/r_1)^\nu$; the exponent $\nu>1$ represents the concentration of the reaction on the remaining cores at higher rate. It builds and relaxes with three time constants, $\tau_\mathrm{sh}/f$, $\tau_\mathrm{sh}$ and $f\,\tau_\mathrm{sh}$, which spread the response of the particles. The shell forms only under sustained lithiation: its steady value is scaled by $1-\exp(-Z^+/Z_c)$, where $Z$ is the change of stoichiometry by lithiation over the last $\tau_Z=1000$~s. A short pulse after a rest therefore sees almost no shell, while a discharge of more than a few minutes sees all of it. At rest, under charge and at low rate the shell term vanishes, so that it does not affect the charge pulses or the titration.

\subsection*{The thermal balance}
The roll and the can are two nodes \cite{Lin2014} with $C_r+C_c=277$~J\,K$^{-1}$ and the entropic coefficients and Arrhenius dependences of \cite{Teodorescu2026}. The heat of the series resistance is released in the roll. The conductance $hA$ and any contact heat outside the voltage sensing belong to the fixture; for this fixture $hA$ is taken from the cooling of the can after the discharges and the contact heat is zero, and both are checked by the thermal closure test of the validation.

\subsection*{Numerical solution}
\begin{figure}[t]\centering
\includegraphics[width=\textwidth]{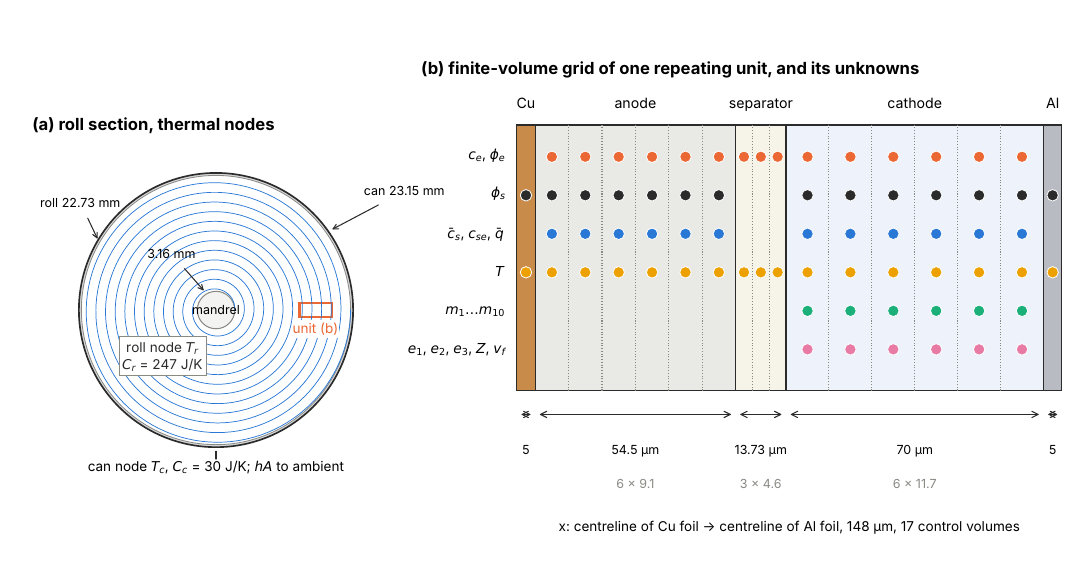}
\caption{Discretisation of the MT-TDFN. (a) Cross-section of the roll (schematic; the cell has about 66 turns) with the radii of the mandrel, the roll and the can, and the two thermal nodes. (b) The finite-volume grid of one repeating unit, from the centreline of the copper foil to that of the aluminium foil, and the unknowns carried in each control volume.}
\label{fig:grid}
\end{figure}

The model is solved by a finite-volume method written for this work, on one repeating unit of the wound stack (Figure~\ref{fig:grid}, Table~\ref{tab:grid}). Because the roll is wound from one long sandwich, every turn contains the same repeating unit; the electrochemistry is solved once for it, and the roll and the can enter the heat balance as two nodes. The roll of the BYD FC4680 has an inner radius of 3.16~mm, an outer radius of 22.73~mm and a height of 71~mm, with about 66 turns of 296.5~\textmu m, each containing two mirrored repeating units; the can has an outer radius of 23.15~mm and a wall of 0.42~mm \cite{Liu2025,Teodorescu2026}. The domain runs from the centreline of the copper foil to that of the aluminium foil, 148~\textmu m in all: 5~\textmu m of copper (half the foil), the 54.5~\textmu m anode coating, the 13.7~\textmu m separator, the 70~\textmu m cathode coating and 5~\textmu m of aluminium \cite{Liu2025,Teodorescu2026}. It is divided into cell-centred control volumes that follow the layers, uniform within each layer: one volume for each foil, six for the anode (9.1~\textmu m each), three for the separator (4.6~\textmu m) and six for the cathode (11.7~\textmu m), 17 in all. One volume per foil is enough because a foil is equipotential across its thickness; more volumes would add face conductances about $10^{10}$ times larger than those of the electrodes and limit the accuracy of the residual. A finer grid of 26 volumes, (1,\,10,\,4,\,10,\,1), was used to identify the interface and gives the same pulse resistance within 0.01~m$\Omega$ from 1~ms to 1~s.

Each variable has an unknown only where its phase exists: the electrolyte concentration and potential in the 15 volumes of the electrodes and separator, the solid potential in the 14 volumes of the electrodes and foils, the three particle states $\bar c_s$, $c_{se}$ and $\bar q$ of the quartic profile in the 12 electrode volumes, the temperature in all 17 volumes, and in the 6 cathode volumes the ten branch occupancies, the three shell components $e_j$, the lithiation memory $Z$ and the film voltage $v_f$; with one auxiliary state of the implementation per cathode volume this gives 193 unknowns (Table~\ref{tab:grid}). The temperature unknowns of the 17 volumes are nearly equal, because conduction across 148~\textmu m is fast; their heat-capacity-weighted mean is the roll node $T_r$. The particle needs no radial grid: the quartic profile replaces the diffusion equation in the sphere by one differential and one algebraic relation per volume (Appendix~A). The flux between two neighbouring volumes uses the harmonic mean of their transport coefficients, which is exact for coefficients that jump at a layer boundary and keeps every balance conservative. The can node is a single further temperature, coupled to the roll temperature through $R_\mathrm{int}$.

The equations are advanced by the implicit (backward) Euler method. At every time step all unknowns are solved together by Newton's method, so that the electrochemical, population, shell and thermal equations are fully coupled within the step. The Jacobian is computed by finite differences on the known sparsity pattern, with the columns grouped so that one residual evaluation serves many columns; the pattern contains the coupling between neighbouring volumes and, because the populations are driven by the mean rate of the whole cathode, the coupling of each occupancy to all cathode concentrations. The linear systems are solved by sparse LU factorisation after two passes of equilibration, in which every row and then every column of the Jacobian is divided by its largest absolute entry; the scaling is needed because the conductances of the metal foils exceed those of the electrodes by many orders of magnitude. Each Newton update is limited to 0.12~V in a potential, 8~K in temperature and 40~\% in a concentration, which keeps the exponential Butler--Volmer terms bounded, and the iteration stops when the largest scaled residual is below $5\times10^{-8}$. The can temperature is advanced after each converged step. The double-layer current enters the two charge balances as $a_s\Cdl[(\phi_s-\phi_e-v_f)^{n+1}-(\phi_s-\phi_e-v_f)^n]/\Delta t$ (with $v_f=0$ in the anode), and $|r_\theta|$ in the population equations is smoothed as $\sqrt{r_\theta^2+\epsilon^2}$ with $\epsilon=10^{-9}$~s$^{-1}$.

The time step is adapted. It starts at 1~ms after every change of current (50~ms for the constant-current discharges). A step is rejected and repeated at 0.4 times its length if Newton fails or the terminal voltage changes by more than 10~mV (5~mV during the discharges); otherwise the next step is 1.6, 1.15 or 0.7 times longer after at most 4, at most 8 or more Newton iterations, up to 30~s (120~s in long rests). A 1C discharge to 2.0~V with 3~h of rest takes about 730 steps and 8~min on one processor core, against about 1~min for the thermal DFN; the 41~h GITT about 6300 steps and 40~min, against 5~min. Both models take nearly the same number of steps (3427 against 3289 for the 13~h pulse test), so the factor of 7 to 8 is the cost per step, and most of it is the Jacobian. The coupling of every occupancy to all cathode concentrations fills dense blocks of the sparsity pattern (9819 non-zeros against 1779), so that 75 groups of columns need one residual evaluation each, against 25: about 143~ms per Jacobian against 14~ms. Without the populations the model needs 43 groups and 55~ms. Since the occupancies are equal in every cathode volume and depend on the concentrations only through the mean rate $r_\theta$, holding them once per cell with an analytic derivative of $r_\theta$ would remove most of this excess. The rest comes from the 1~ms steps after every change of current, which the double layer and film require, and from time constants that span 1~ms to $3\times10^4$~s. With the double layer, the populations and the shell switched off the code reproduces the thermal DFN of \cite{Teodorescu2026} to $10^{-4}$~V, and for the same particle profile it agrees with PyBaMM \cite{Sulzer2021} within 0.5~mV \cite{Teodorescu2026}.

\begin{table}[t]\centering\small
\caption{Grid of the repeating unit and the unknowns per control volume.}
\label{tab:grid}
\setlength{\tabcolsep}{4pt}
\begin{tabular}{@{}lrrrp{5.4cm}r@{}}\toprule
Layer & Thickness (\textmu m) & Volumes & Width (\textmu m) & Unknowns per volume & Total\\\midrule
Cu foil (half) & 5.0 & 1 & 5.0 & $\phi_s$, $T$ & 2\\
anode & 54.5 & 6 & 9.1 & $c_e$, $\phi_e$, $\phi_s$, $\bar c_s$, $c_{se}$, $\bar q$, $T$ & 42\\
separator & 13.7 & 3 & 4.6 & $c_e$, $\phi_e$, $T$ & 9\\
cathode & 70.0 & 6 & 11.7 & as anode, $+$ $m_1\ldots m_{10}$, $e_1\ldots e_3$, $Z$, $v_f$, 1 auxiliary & 138\\
Al foil (half) & 5.0 & 1 & 5.0 & $\phi_s$, $T$ & 2\\\midrule
repeating unit & 148.2 & 17 & & & 193\\
can & 420 (wall) & 1 node & & $T_c$ & 1\\
\bottomrule\end{tabular}
\end{table}

\section*{Experimental}
\begin{figure}[t]\centering
\includegraphics[width=\textwidth]{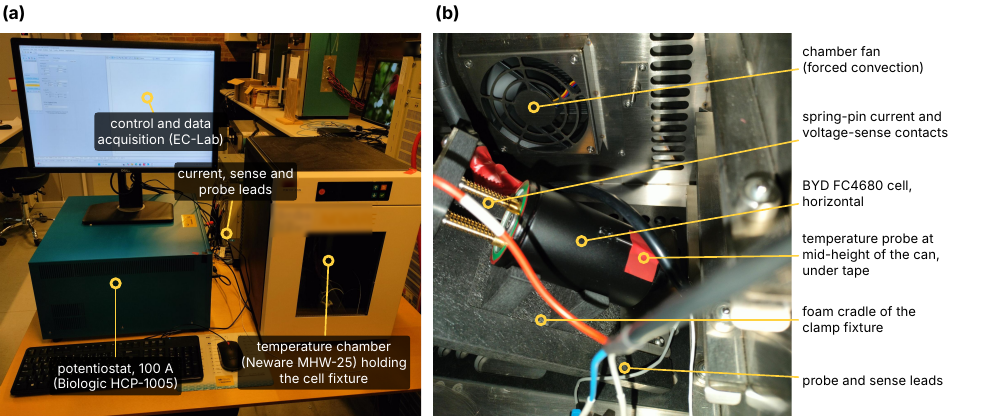}
\caption{Test set-up. (a) Laboratory: the 100~A potentiostat (Biologic HCP-1005), the temperature chamber (Neware MHW-25) that holds the fixture, and the computer for control and data acquisition. (b) Inside the chamber: the cell lying horizontally in the foam cradle of the clamp fixture, with the spring-pin current and voltage-sense contacts at one end, the PT100 temperature probe at mid-height of the can, and the chamber fan.}
\label{fig:setup}
\end{figure}
The cell is a BYD FC4680 LFP/graphite cylindrical cell of 15~A\,h nominal capacity, the cell c1 of \cite{Teodorescu2026}, whose construction is documented by Liu et al.\ \cite{Liu2025}; in this test it delivered 15.11~A\,h at 1C to 2.0~V. All tests reported here were run on one channel of a Biologic HCP-1005 potentiostat (100~A), in a clamp fixture in a chamber at 25~$^\circ$C; the cell settled at 24.0~$^\circ$C. One PT100 temperature probe on the middle of the can was recorded on the analogue input of the same channel. Charging was at constant current and constant voltage (CC--CV): 1C to 3.65~V, held until the current fell to C/20 (0.75~A). The set-up is shown in Figure~\ref{fig:setup}: the instruments in panel (a), the cell in its fixture in panel (b). Five blocks were run; they keep the labels of the test plan, in which block E, at other temperatures, is left for future work:
\begin{itemize}
\item[A] pulses of 10~s at 0.5C, 1C and 2C (measured currents 7.53, 15.13 and 30.33~A) in discharge and charge, each followed by 10~min of rest, at 90, 70, 51, 27 and 8~\% state of charge (SOC), reached by 1C discharge and 1~h of rest; at 51~\% also a 60~s 1C and a 30~s 2C discharge pulse with 20~min of rest;
\item[B] three 3~h relaxations: after a 1C and a 2C discharge to 2.0~V from full, and after 30~min of 1C discharge from full;
\item[C] a test by the galvanostatic intermittent titration technique (GITT) at about C/10, ten steps of 1~h with 1~h of rest in discharge (1.45~A), and in charge (1.60~A) nine steps of 1~h and a final step to 3.65~V;
\item[D] a 30~min dynamic profile of 1~s steps from 80~\% SOC, peaks of about $\pm$2C, mean 0.5C discharge, net 3.79~A\,h, followed by 1~h of rest;
\item[F] at 90, 70, 50, 30 and 10~\% SOC: galvanostatic electrochemical impedance spectroscopy (EIS) from 10~kHz to 10~mHz with an amplitude of about 0.1~A (73~mA RMS recorded); $\pm$0.5C square waves at nominally 1, 10 and 100~Hz (measured 1.00, 9.90 and 90.9~Hz) for 60~s each; and 60~s 1C pulses with a $\pm$0.5C, 10~Hz ripple in discharge and in charge.
\end{itemize}
During pulses and the dynamic profile the voltage and current were logged every 1~ms. The first 5~s of the rest periods (block A: 10~s) were logged at 1~ms, starting 45 to 50~ms after the current step, and the remainder every 1~s. The constant-current discharges of the same cell in \cite{Teodorescu2026}, logged at 10~Hz, are used to check repeatability. The datasheet of the cell does not recommend continuous discharge at 2C; the 2C discharge is used only to identify the end-of-discharge shell.

\section*{Lab results}
\begin{figure}[t]\centering
\includegraphics[width=\textwidth]{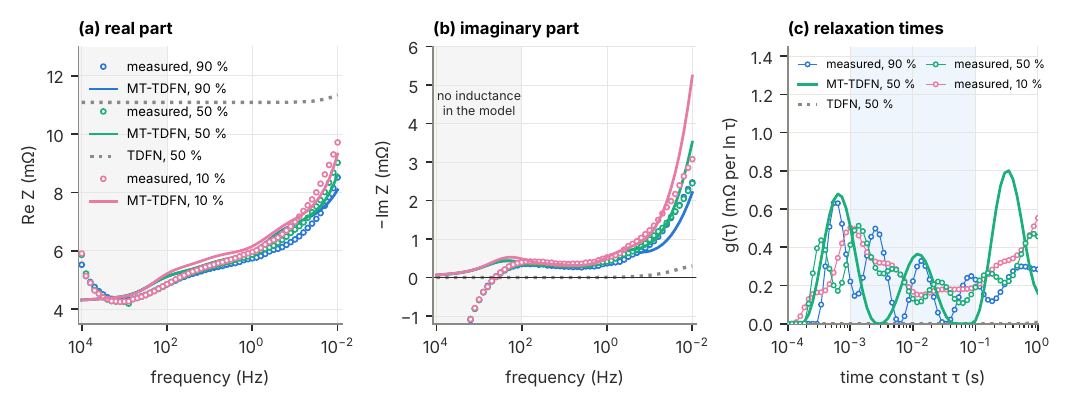}
\caption{Impedance from 10~kHz to 10~mHz, measured (symbols) at 90, 50 and 10~\% SOC, MT-TDFN (lines) and, at 50~\% SOC, the TDFN of \cite{Teodorescu2026} (grey dotted, all three panels). (a) Real and (b) imaginary part against frequency; above 100~Hz (grey) the response is inductive and the models have no inductance. (c) Distribution of relaxation times up to 1~s, where the data still determine it, computed by the same method from the measured impedance at 90, 50 and 10~\% SOC and from the modelled impedance at 50~\% SOC; the shaded band is the fast window, 1 to 100~ms. The model impedance is obtained from its response to a 0.5~A current step.}
\label{fig:eis}
\end{figure}

This section reports what the cell shows on each time scale and why the thermal DFN of \cite{Teodorescu2026} (TDFN), with its published parameters and the $hA$ of the present fixture, does not reproduce it. Each observation motivates one element of the MT-TDFN, named at the end of each paragraph. The TDFN (dotted) and the MT-TDFN (lines) are added to Figure~\ref{fig:eis} for this purpose; the pulse, titration and discharge data are shown with both models in the validation section. A repeatability check, reported first, has no model counterpart: it bounds the part of a difference that can be attributed to the test rather than to the model.

\paragraph{Repeatability.} The same cell was discharged at 1C and 2C to 2.0~V in the earlier test of \cite{Teodorescu2026}, in another fixture and on another tester. The delivered charge differs by 1.2 and 0.5~\% (15.11 and 14.37~A\,h in this test against 15.30 and 14.44~A\,h in \cite{Teodorescu2026}), and the voltages after the cut-off agree within 10~mV (1C) and 17~mV (2C) at 1~s and within 9 and 6~mV from 3 to 3000~s. Before 0.1~s the earlier record has no samples, so the fast time window is analysed on the present data only.

\paragraph{A state-of-charge-independent fast window.} The impedance at the five states of charge (Figure~\ref{fig:eis}) crosses the real axis at 4.43~m$\Omega$ near 400~Hz at every SOC, and its distribution of relaxation times (DRT), computed as described in the Identification section, places the ohmic resistance at 4.18 to 4.26~m$\Omega$ between 30 and 90~\% SOC. The arc between 1 and 100~ms carries 0.9 to 1.2~m$\Omega$, with its main peak at 1.0 to 2.5~ms. The pulses of block A show the same time window in the time domain: from 1~ms to 0.1~s, $\Delta V/\Delta I$ rises from 4.7--5.2 to 5.95--6.35~m$\Omega$ at all states of charge, rates and directions. The TDFN has no arc: without a double layer its voltage jumps at once, and its impedance stays at 11.1~m$\Omega$ from 10~kHz to 1~Hz at 50~\% SOC (12.6 and 14.6~m$\Omega$ at 90 and 10~\% SOC). This time window motivates the double layer at both electrodes and the re-identified kinetics.

\paragraph{A third group of relaxation times near 10~ms.} The DRT has three groups below 1~s: near 1~ms, near 10~ms and near 0.3~s (Figure~\ref{fig:eis}c); the individual peaks inside a group shift with the state of charge and with the regularisation. The group near 10~ms is present at every state of charge. Integrated from 3 to 40~ms it carries 0.39 to 0.55~m$\Omega$, with a logarithmic-mean time constant of 9.5 to 10.9~ms (Table~\ref{tab:fastsoc}); moving either limit of the integration by one point of the grid of time constants changes the resistance by up to 0.06~m$\Omega$ and the time constant by up to 1.9~ms. Four observations place this group in a resistive film or contact at the cathode rather than in a third reaction. The two double layers account for two groups only. A model without a film has no group near 10~ms (Impedance, in the validation). Per unit of particle surface, the group gives a capacitance of 150~\textmu F\,cm$^{-2}$ if placed on the anode, equivalent to a dielectric layer thinner than 0.1~nm, which is not physical, and 12~\textmu F\,cm$^{-2}$ with a resistance of 893~$\Omega$\,cm$^2$ on the cathode, a layer of the order of a nanometre. And a contact impedance, which Gaber\v{s}\v{c}ek et al.\ attribute to the contact between the current collector and the electrode material, is known to give an arc of this kind \cite{Gaberscek2008}. The two film parameters are taken from this group, $R_f=0.47$~m$\Omega$ for the cell and $\tau_f=R_fC_f=11$~ms, both inside the ranges above. This group motivates the surface film of the cathode.

\begin{table}[t]\centering\small
\caption{The fast window at the five states of charge of block F. Group near 10~ms: resistance and logarithmic-mean time constant of the measured distribution of relaxation times between 3 and 40~ms. $|Z|$: fundamental impedance of the $\pm$0.5C square waves (fundamental current amplitude about 9.6~A) / small-signal impedance (0.1~A) interpolated to the same frequency. Last column: change of the ripple impedance at 9.9~Hz when a 1C discharge / charge is superimposed, mean from 5~s to the end of the 60~s pulse.}
\label{tab:fastsoc}
\setlength{\tabcolsep}{5pt}
\begin{tabular}{@{}ccccccc@{}}\toprule
SOC & \multicolumn{2}{c}{Group near 10~ms} & \multicolumn{3}{c}{$|Z|$, square wave / small signal (m$\Omega$)} & Change under 1C\\
(\%) & (m$\Omega$) & (ms) & 1.00~Hz & 9.90~Hz & 90.9~Hz & discharge / charge (\%)\\\midrule
90 & 0.39 & 9.5 & 5.73 / 5.76 & 5.36 / 5.39 & 4.91 / 4.89 & $-0.4$ / $-1.2$\\
70 & 0.46 & 10.2 & 5.84 / 5.87 & 5.41 / 5.44 & 4.91 / 4.89 & $-0.2$ / $-1.7$\\
50 & 0.53 & 10.4 & 5.91 / 5.88 & 5.47 / 5.45 & 4.94 / 4.90 & $-0.6$ / $-1.4$\\
30 & 0.51 & 10.9 & 5.96 / 5.97 & 5.49 / 5.50 & 4.95 / 4.92 & $-0.1$ / $-1.4$\\
10 & 0.55 & 9.8 & 6.00 / 5.99 & 5.51 / 5.50 & 4.94 / 4.91 & $-0.7$ / $-1.4$\\
\bottomrule\end{tabular}
\end{table}

\paragraph{Linearity of the fast window.} The impedance was measured with a current amplitude of 0.1~A. The fundamental impedance computed from the $\pm$0.5C square waves, whose fundamental has an amplitude of about 9.6~A, differs from it by at most 0.7~\% at 1 and 10~Hz and by at most 0.9~\% at 91~Hz, at every state of charge (Table~\ref{tab:fastsoc}). Superimposing a 1C current on the 10~Hz ripple lowers the ripple impedance by 0.1 to 0.7~\% in discharge and by 1.2 to 1.7~\% in charge, over a pulse during which the can warms by about 0.4~K. The cell is therefore linear in this time window up to peaks of 1.5C. Up to 1~s the pulse resistance is also nearly independent of the rate: at 51~\% SOC it is 7.20, 7.19 and 7.07~m$\Omega$ at 0.5C, 1C and 2C.

\paragraph{A sublinear 1--10~s window.} Between 1~s and 10~s the pulse resistance of block A grows by 2.1~m$\Omega$ at 51~\% SOC (from 7.19 to 9.27~m$\Omega$ at 1C; shown with the models in the validation), and here the cell is clearly nonlinear: the 10~s resistance falls with current at every SOC, by 6 to 10~\% from 0.5C to 2C in discharge and 8 to 16~\% in charge (9.49, 9.27, 8.64~m$\Omega$ at 51~\%). Heating during a 10~s pulse is below 0.5~K and lowers the resistance by about 1~\%, a small part of this fall. Below 30~\% SOC the discharge resistance rises steeply (11.5~m$\Omega$ at 8~\%) while the charge resistance stays between 8.2 and 9.9~m$\Omega$. The 10~s resistance of the TDFN also falls with current, through its Butler--Volmer kinetics, but almost all of it is present at 1~ms: it grows by 0.2~m$\Omega$ between 1 and 10~s against 1.2 to 2.3~m$\Omega$ measured. This time window motivates the fast branch populations.

\begin{figure}[t]\centering
\includegraphics[width=\textwidth]{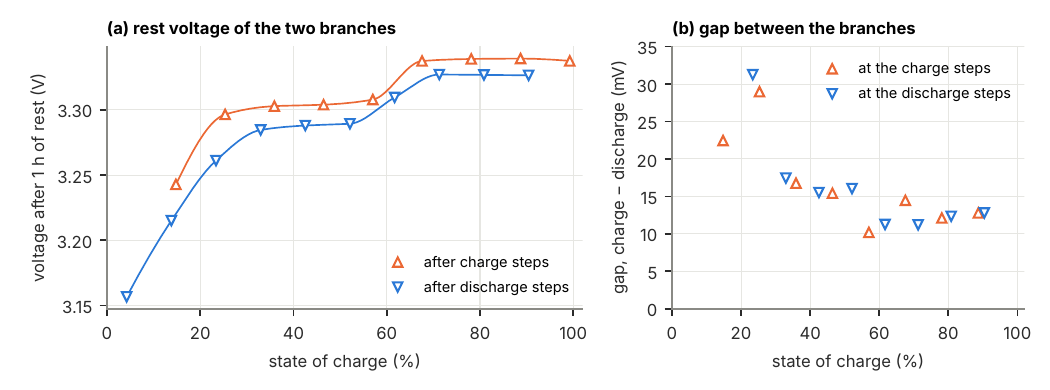}
\caption{Hysteresis in the GITT of block C. (a) Voltage after 1~h of rest following the discharge and the charge steps, against the state of charge (charge counted from full, relative to 15.11~A\,h); the lines are monotone interpolations. (b) Gap between the two branches at the state of charge of each step, with the other branch interpolated.}
\label{fig:hyst}
\end{figure}

\paragraph{Slow relaxation and hysteresis at C/10.} The GITT shows the two signatures of the LFP plateau. After each 1~h step at C/10 between 1 and 97~\% SOC the voltage recovers about 10~mV within 1~s, 12 to 16~mV within 10~s and a further 13 to 27~mV over the following hour, so that most of the recovery at this low current is slow. After 1~h of rest the voltage after the charge steps lies above that after the discharge steps at every state of charge (Figure~\ref{fig:hyst}): by 10 to 17~mV between 35 and 90~\% SOC and by 22 to 31~mV between 14 and 25~\% SOC. The slow part does not scale with current as a resistance would: the 15 to 32~mV recovered between 1~s and 1~h after a C/10 step is a quarter to a half of the 60~mV recovered between 1~s and 20~min after a 60~s pulse at 1C, at a tenth of the current. The TDFN has no hysteresis: its voltages after rest following charge and discharge steps coincide, and it relaxes with the single time constant of its particle profile, recovering 17 to 24~mV after 1~h against 25 to 43~mV measured. These signatures motivate the slow branch populations.

\paragraph{End of discharge.} In the discharges to 2.0~V of block B the voltage at 2C falls below that at 1C, from 80~\% depth of discharge on, by an amount that grows to more than three times the mid-range difference, and after the cut-off the voltage recovers by 0.8~V within 100~s. This signature motivates the resistive lithiated shell.

\paragraph{Thermal.} From the start of the discharge at 24.0~$^\circ$C the can rose by 13.2~K at 1C and 23.4~K at 2C, peaking 19 and 28~s after the cut-off. The cooling time constant was 835~s after 1C and 770~s after 2C, against 935~s in the fixture of \cite{Teodorescu2026}; with $hA\,\tau\approx315$~J\,K$^{-1}$ this gives $hA=0.39$~W\,K$^{-1}$ for the present fixture, which is used in all simulations below. The thermal part of the TDFN is kept unchanged.

\paragraph{Possible bias in the data.} Five features of the test limit how closely any model can be expected to agree. (i) The delivered charge at 1C and 2C differs by 1.2 and 0.5~\% between this test and that of \cite{Teodorescu2026} on the same cell, so the capacity lost from 1C to 2C is known only within about 0.1~A\,h (0.74~A\,h in this test, 0.86~A\,h in \cite{Teodorescu2026}). (ii) The states of charge of blocks A and D were set by counting charge from full; at 8~\% SOC, on the steep end of the voltage curve, an error of 1~\% in SOC changes the open-circuit voltage by about 6~mV and moves the pulse closer to or further from the end of discharge. (iii) The rests are logged from 45 to 50~ms after the current step, so the first 45~ms of a relaxation are not measured. (iv) The single temperature probe measures the middle of the can; during the 2C discharge the roll is warmer than the can, and the can temperature is a lagging measure of the temperature that sets the transport properties. (v) The 2C discharge exceeds the continuous rating of the datasheet: the can heats by 23~K, and the differences of temperature and state of charge inside the roll, which the model does not resolve, are largest in this test.

\section*{Identification}
The parameters of a DFN are not all identifiable from constant-current data \cite{Forman2012,Andersson2022}. The model is therefore identified in three steps, each on the time window that it dominates: the interface, the end of discharge and the branch populations. The dynamic profile of block D enters no step. Of the pulse train at 8~\% SOC, only the first second of the 1C discharge pulse is used, in the interface step.

\emph{Interface.} The impedance enters the identification in two places only: its high-frequency resistance $R_0$ sets the series resistance, raised so that the instantaneous resistance of the model with the double layer on equals $R_0$, and its group of relaxation times near 10~ms sets $R_f$ and $C_f$ of the cathode film (Lab results). The rest of the impedance is used as a test (Figure~\ref{fig:eis}). The two capacitances and scaling factors on the two rate constants are identified on four 1C pulses, discharge and charge at 51~\% SOC and discharge at 90 and 8~\% SOC, on $\Delta V/\Delta I$ at 1, 2, 5, 10, 20, 50, 100, 200, 500 and 1000~ms after the step, by the Nelder--Mead simplex method \cite{Nelder1965}, with the composition factor of $i_0$ fixed at $c^*$ in both electrodes.

\emph{End of discharge.} The shell parameters, the width $w$ of the end-of-lithiation drop and the cathode diffusivity were searched on the 1C and 2C discharges to 2.0~V of block B, with populations from a first identification in place; the populations were then identified again with the shell in place (below), and the discharges recomputed with the final set. The cost combined the voltage against delivered charge from 6~A\,h to the cut-off, the delivered charge and the voltage from 1~s to 3000~s after the cut-off, at both rates. Changes of tortuosity (Bruggeman exponent up to 3 in all layers), of the anode diffusivity, a cathode diffusivity that falls toward full lithiation, and a three-class distribution of cathode particle size were tried first; none reproduced the gradual fall of the voltage over the last 3~A\,h and the larger loss at 2C, and they were not retained. The search changed the cathode diffusivity to the value of Table~\ref{tab:par}, set $w=0.13$, and gave $R_\mathrm{sh}=0.33$~V, $\mu=24$, $\nu=2.4$, $\tau_\mathrm{sh}=5$~s and $f=20$ at $\theta_n=0.9$. The scale $Z_c$ of the lithiation memory was set so that the shell does not act in the 10~s pulses after 1~h of rest.

\emph{Branch populations.} Under a prescribed current, a shift of the cathode potential that is the same in every control volume shifts the terminal voltage by the same amount and leaves the potentials, concentrations and reaction distribution unchanged; only the heat changes. Because the populations are driven by the mean rate of the cathode, the voltage of the MT-TDFN is therefore, up to the small change of temperature, that of the model without populations plus $\sum_k a_k b\,m_k(t)$, where $m_k(t)$ follow from the measured current alone. The identification is therefore a linear least-squares problem in the amplitudes. The model without populations, but with the shell and the cathode film, was run once over the measured current of blocks A (13~h) and C (41~h), giving the voltage $V_0(t)$, and the amplitudes solve
\begin{equation}\label{eq:nnls}
\min_{a_1,\ldots,a_K\,\ge\,0}\ \sum_i\Big[\Delta V_\mathrm{meas}(t_i)-\Delta V_0(t_i)-\sum_{k=1}^{K}a_k\,\Delta\big(b\,m_k\big)(t_i)\Big]^2+\lambda\sum_{k=2}^{K-1}\big(a_{k+1}-2a_k+a_{k-1}\big)^2 .
\end{equation}
The times $t_i$ are 1, 2, 3, 5, 7, 10, 15, 20, 30, 45, 60, 100 \ldots\ 3590~s after every current change. $\Delta$ denotes the change from the start of the pulse, rest or GITT step that contains $t_i$, which removes the errors of the equilibrium potential, which are not dynamics; the voltage at the end of each GITT rest, which carries the hysteresis, enters without this difference. The occupancies $m_k(t)$ follow from the measured current in closed form (Appendix~B) for given switching constants $\chi_l$, $\chi_d$ and slope $\beta$ of the lithiation branch. The second term penalises the second difference of $a_k$ over $\ln\tau_k$ with the weight $\lambda$, so that the amplitudes vary smoothly from one relaxation time to the next. The constraint $a_k\ge0$ makes Eq.~\ref{eq:nnls} a non-negative least-squares problem: an ordinary least-squares problem in which the unknowns, here the amplitudes, are not allowed to be negative. It is solved for each $(\chi_l,\chi_d,\beta)$ on a grid, and the set with the lowest cost is kept. The coefficient $\gamma$ of E6, which widens the lithiation branch beyond the GITT range, is zero in this step and is searched afterwards on the 1C discharge to 2.0~V. The pulse train at 8~\% SOC, the charge and the first rest of each block, and the last discharge and charge steps of the GITT were excluded, because they lie outside the GITT range of $U_\mathrm{eq}$. The identified set was then checked by running the full model over the same blocks.

\emph{Fixture.} The conductance follows from the cooling time constant of the can after each discharge, $hA = (C_r+C_c)_\mathrm{eff}/\tau$, with the product $hA\,\tau\approx 315$~J\,K$^{-1}$ found constant in three earlier tests of the same cell \cite{Teodorescu2026}.

\emph{Impedance analysis.} The DRT was computed, with the series of resistance--capacitance elements of the linear Kramers--Kronig test \cite{Schonleber2014}, from the impedance between 10~mHz and 1.3~kHz with a series resistance and inductance and 121 relaxation times between $10^{-5}$ and $10^3$~s, by least squares with non-negative weights and second-difference regularisation. Above about 10~s the distribution is an extrapolation of the 10~mHz end of the data.

\section*{Experimental validation}

The model with the parameters of Table~\ref{tab:par} is compared here with the measurements of blocks A to D. The dynamic profile of block D entered no identification step, and the pulse train at 8~\% SOC only through the first second of one pulse; the other data were used for the identification of the time window named in each case. Every comparison also shows the TDFN of \cite{Teodorescu2026} with its published parameters; only the fixture is changed, to the $hA$ of the present test and no contact heat, as for the MT-TDFN. Table~\ref{tab:cmp} summarises the errors of both models.

\begin{table}[p]\centering\scriptsize
\caption{Parameters of the MT-TDFN for the BYD FC4680 cell. Bold: parameters that are not in the thermal DFN of \cite{Teodorescu2026}, with how each is derived in this work (Identification section). \cite{Teodorescu2026}: the parameter set of that work, with its provenance tags there. $^{\dagger}$Value changed from \cite{Teodorescu2026}, with the data it was identified on.}
\label{tab:par}
\setlength{\tabcolsep}{4pt}\renewcommand{\arraystretch}{1.0}
\begin{tabular}{@{}>{\raggedright\arraybackslash}p{4.9cm}>{\raggedright\arraybackslash}p{3.9cm}>{\raggedright\arraybackslash}p{6.8cm}@{}}\toprule
Quantity & Value & Source or derivation\\\midrule
\multicolumn{3}{@{}l}{\emph{Cell}}\\
winding length; electrode height & 5.37 m; 69.0 mm & \cite{Teodorescu2026}\\
roll core / outer radius; can outer radius, wall & 3.16 / 22.7 mm; 23.15, 0.42 mm & \cite{Teodorescu2026}\\
Cu / Al foil thickness & 10.0 / 10.0 \textmu m & \cite{Teodorescu2026}\\
capacity at 1C to 2.0 V & 15.11 A\,h & measured, block B\\
series resistance of \cite{Teodorescu2026} (hardware, collection, can) & 2.23 m$\Omega$ & \cite{Teodorescu2026}\\
series resistance added$^{\dagger}$ & 1.76 m$\Omega$ & from $R_0$ of the impedance\\
\multicolumn{3}{@{}l}{\emph{Negative electrode (graphite)}}\\
coating thickness; porosity & 54.5 \textmu m; 0.319 & \cite{Teodorescu2026}\\
particle radius; $c_{s,\max}$ & 4.80 \textmu m; 31\,400 mol\,m$^{-3}$ & \cite{Teodorescu2026}\\
stoichiometry at 100 / 0~\% SOC & 0.796 / 0.00163 & \cite{Teodorescu2026}\\
solid diffusivity; solid conductivity & $9.60\times10^{-15}$ m$^2$\,s$^{-1}$; 7.46 S\,m$^{-1}$ & \cite{Teodorescu2026}\\
open-circuit potential $U_-(\theta_-)$ & tabulated & \cite{Teodorescu2026}\\
rate constant$^{\dagger}$ & $6.58\times$ that of \cite{Teodorescu2026} & four 1C pulses\\
\textbf{double-layer capacitance $\bm{C_{\mathrm{dl},-}}$} & \textbf{0.045 F\,m$^{-2}$} & Nelder--Mead on $\Delta V/\Delta I$ from 1~ms to 1~s of four 1C pulses, with $k_\pm$\\
\textbf{composition of $\bm{i_0}$, $\bm{c^{\ast}/c_{s,\max}}$} & \textbf{0.420} & fixed; set at the first identification at 51~\% SOC; $k_\pm$ are identified with it\\
\multicolumn{3}{@{}l}{\emph{Separator}}\\
thickness; porosity & 13.7 \textmu m; 0.470 & \cite{Teodorescu2026}\\
\multicolumn{3}{@{}l}{\emph{Positive electrode (LiFePO$_4$)}}\\
coating thickness; porosity & 70.0 \textmu m; 0.331 & \cite{Teodorescu2026}\\
particle radius; $c_{s,\max}$ & 0.500 \textmu m; 21\,200 mol\,m$^{-3}$ & \cite{Teodorescu2026}\\
stoichiometry at 100 / 0~\% SOC & 0.0875 / 0.950 & \cite{Teodorescu2026}\\
solid conductivity & 0.800 S\,m$^{-1}$ & \cite{Teodorescu2026}\\
equilibrium potential $U_\mathrm{eq}(\theta)$$^{\dagger}$ & tabulated & rest voltages of the GITT\\
end-of-lithiation tail $A$, $w$ ($n=2.58$)$^{\dagger}$ & 4.98 V, 0.13 & 1C, 2C to 2.0 V\\
solid diffusivity$^{\dagger}$ & $1.5\times10^{-16}$ m$^2$\,s$^{-1}$ & 1C to 2.0 V\\
rate constant$^{\dagger}$ & $2.28\times$ that of \cite{Teodorescu2026} & four 1C pulses\\
\textbf{double-layer capacitance $\bm{C_{\mathrm{dl},+}}$} & \textbf{1.33 F\,m$^{-2}$} & as $C_{\mathrm{dl},-}$\\
\textbf{surface film $\bm{R_f}$; $\bm{C_f}$} & \textbf{0.0893 $\Omega$\,m$^2$; 0.123 F\,m$^{-2}$} & resistance and time constant (11~ms) of the group of relaxation times near 10~ms; placed on the cathode, where $C_f$ is physical\\
\textbf{composition of $\bm{i_0}$, $\bm{c^{\ast}/c_{s,\max}}$} & \textbf{0.561} & as for the anode\\
\multicolumn{3}{@{}l}{\emph{\textbf{Branch populations}}}\\
\textbf{switching constants $\bm{\chi_l}$ / $\bm{\chi_d}$} & \textbf{250 / 160} & grid search: lowest cost of the least-squares fit of $a_k$ below, blocks A, C\\
\textbf{lithiation-branch slope $\bm{\beta}$; growth $\bm{\gamma}$} & \textbf{1.2; 22} & $\beta$ on the same grid; $\gamma$ searched on the 1C discharge to 2.0~V\\
\textbf{relaxation times $\bm{\tau_k}$} & \textbf{1, 3, 10, \ldots, $\bm{3\times10^4}$ s} & fixed: two per decade, spanning the test from 1~s to 8~h\\
\textbf{amplitudes $\bm{a_k}$, $\bm{\tau_k=1}$--100 s} & \textbf{24.8, 23.0, 20.9, 17.8, 13.3 mV} & least squares with $a_k\ge0$ and smoothness penalty (Eq.~\ref{eq:nnls}) on the voltage changes of blocks A and C and the GITT rest ends\\
\textbf{amplitudes $\bm{a_k}$, $\bm{\tau_k=300}$--$\bm{3\times10^4}$ s} & \textbf{8.3, 4.1, 2.1, 2.3, 3.4 mV} & as above\\
\multicolumn{3}{@{}l}{\emph{\textbf{Lithiated shell}}}\\
\textbf{scale $\bm{R_\mathrm{sh}}$; reference $\bm{\theta_n}$} & \textbf{0.33 V; 0.9} & $R_\mathrm{sh}$ searched on the 1C and 2C discharges to 2.0~V (voltage from 6~A\,h to cut-off and relaxation); $\theta_n$ fixed, normalisation\\
\textbf{exponents $\bm{\mu}$, $\bm{\nu}$} & \textbf{24, 2.4} & same search; $\nu$ from the extra loss at 2C\\
\textbf{time constant $\bm{\tau_\mathrm{sh}}$; spread $\bm{f}$} & \textbf{5 s; 20} & same search, on the relaxation after the cut-off\\
\textbf{charge scale $\bm{Z_c}$; memory $\bm{\tau_Z}$} & \textbf{0.1; 1000 s} & $Z_c$ set so that the shell is absent in the 10~s pulses after 1~h of rest; $\tau_Z$ fixed, longer than any pulse train\\
\multicolumn{3}{@{}l}{\emph{Electrolyte}}\\
initial concentration; transference number & 1000 mol\,m$^{-3}$; 0.259 & \cite{Teodorescu2026}\\
diffusivity, conductivity, Bruggeman exponent & correlations, 1.5 & \cite{Teodorescu2026}\\
\multicolumn{3}{@{}l}{\emph{Thermal}}\\
heat capacity of roll / rest of cell & 247 / 30 J\,K$^{-1}$ & \cite{Teodorescu2026}\\
through-plane conductivity of the roll & 1.05 W\,m$^{-1}$\,K$^{-1}$ & \cite{Teodorescu2026}\\
entropic coefficients $\partial U/\partial T$, $-$ / $+$ & 0.0331 / $-$0.0275 mV\,K$^{-1}$ & \cite{Teodorescu2026}\\
activation energies, rate constant $-$ / $+$ & 55.0 / 35.0 kJ\,mol$^{-1}$ & \cite{Teodorescu2026}\\
activation energies, diffusivity $-$ / $+$ & 30.0 / 18.8 kJ\,mol$^{-1}$ & \cite{Teodorescu2026}\\
activation energy, electrolyte transport & 17.1 kJ\,mol$^{-1}$ & \cite{Teodorescu2026}\\
can--ambient conductance $hA$$^{\dagger}$ & 0.39 W\,K$^{-1}$ & cooling after discharge\\
contact heat outside the voltage sensing$^{\dagger}$ & 0 & thermal closure test\\
\bottomrule\end{tabular}
\end{table}

\begin{table}[t]\centering\small
\caption{Errors of the TDFN of \cite{Teodorescu2026} and of the MT-TDFN against the measurements. RMS unless stated; ranges are over the pulses, states of charge or rates given. The value closer to the measurement is in bold in each row.}
\label{tab:cmp}
\setlength{\tabcolsep}{4pt}\begin{tabular}{@{}p{6.4cm}p{2.9cm}p{2.9cm}@{}}\toprule
Quantity & TDFN & MT-TDFN\\\midrule
$\Delta V/\Delta I$, 1~ms to 1~s, ten pulses (m$\Omega$) & 2.4 to 6.2 & \textbf{0.03 to 0.17}\\
Re $Z$, 100~Hz to 10~mHz, largest difference at 90, 50, 10~\% (m$\Omega$) & 6.2 to 9.7 & \textbf{0.43 to 0.58}\\
10~s pulse resistance, per train, 90 to 8~\% SOC (m$\Omega$) & 0.94 to 2.99 & \textbf{0.26 to 0.71}\\
growth from 1 to 10~s, 51~\% SOC (m$\Omega$; measured 1.2 to 2.3) & 0.2 & \textbf{1.5 to 2.2}\\
GITT, voltage after 1~h rest, 17 steps (mV) & 19.3 (max 34.5) & \textbf{4.4 (max 10.0)}\\
GITT, recovery at 1~s / 1~h (mV) & 7.6 / 16.4 & \textbf{0.5 / 5.7}\\
charge to 2.0~V, 1C / 2C (A\,h; measured 15.11 / 14.37) & 15.06 / 14.46 & \textbf{15.08 / 14.44}\\
voltage up to 12~A\,h, 1C / 2C (mV) & 21.8 / 36.9 & \textbf{9.1 / 16.4}\\
relaxation after the cut-off, largest error 0.1~s to 1000~s, 1C / 2C (mV) & 183 / 195 & \textbf{157 / 145}\\
can temperature, discharge and 1~h rest, 1C / 2C (K) & \textbf{0.50 / 0.83} & 0.52 / 1.76\\
dynamic profile, voltage / following 1~h rest (mV) & 19.1 / 12.8 & \textbf{13.4 / 1.6}\\
dynamic profile, can temperature (K) & 0.48 & \textbf{0.45}\\
\bottomrule\end{tabular}
\end{table}

\subsection*{The interface: 1~ms to 1~s}
\begin{figure}[t]\centering
\includegraphics[width=\textwidth]{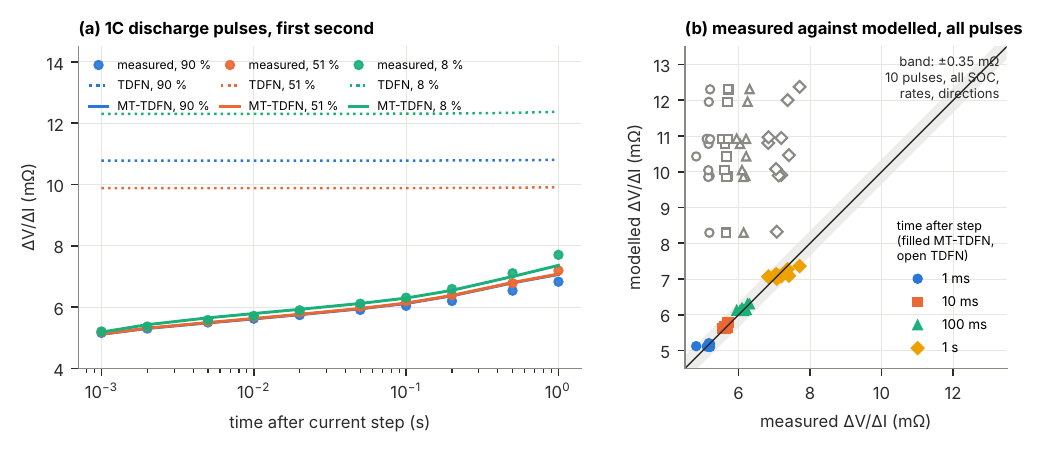}
\caption{The interface. (a) $\Delta V/\Delta I$ during the first second of the 1C discharge pulses of block A at 90, 51 and 8~\% SOC: measured (symbols), TDFN of \cite{Teodorescu2026} (dotted) and MT-TDFN (lines). (b) Measured against modelled $\Delta V/\Delta I$ at 1~ms, 10~ms, 100~ms and 1~s for all ten pulses of the fast-window analysis, MT-TDFN (filled) and TDFN (open); the band is $\pm0.35$~m$\Omega$.}
\label{fig:fast}
\end{figure}

With the double layer on, the instantaneous resistance of the parameter set of \cite{Teodorescu2026} is 2.48~m$\Omega$, against the measured 4.24~m$\Omega$; the series resistance was raised by the difference, 1.76~m$\Omega$. With the cathode film taken from the impedance ($R_f=0.47$~m$\Omega$ for the cell, $\tau_f=11$~ms), the identification on the first second of four 1C pulses (discharge and charge at 51~\% SOC, discharge at 90 and 8~\% SOC) gives
\begin{equation*}
C_{\mathrm{dl},+} = 1.33~\mathrm{F\,m^{-2}},\quad C_{\mathrm{dl},-} = 0.045~\mathrm{F\,m^{-2}},\quad k_+ = 2.28\,k_+^{(0)},\quad k_- = 6.58\,k_-^{(0)},
\end{equation*}
with $k^{(0)}$ the rate constants of \cite{Teodorescu2026}, at a residual of 0.09~m$\Omega$ RMS over 1~ms to 1~s (0.11~m$\Omega$ without the film). On the six pulses not used (charge at 90 and 8~\% SOC, discharge at 70 and 27~\%, 0.5C and 2C discharge at 51~\%) the residual is 0.04 to 0.17~m$\Omega$, and at every time from 1~ms to 1~s the model lies within 0.35~m$\Omega$ of the measurement (Figure~\ref{fig:fast}b). The two capacitances differ by a factor of 30 per unit particle area. The cathode value is high for a bare surface; it includes the carbon coating and conductive additive of the LiFePO$_4$ electrode, whose area is not counted in $a_s$, while the anode value is typical of graphite. With one capacitance for both electrodes the model rose too fast between 10 and 100~ms and too little between 0.1 and 1~s (residual 0.27 to 0.33~m$\Omega$): the two electrodes charge on different time scales, which spreads the response over three decades as measured. The populations, whose shortest relaxation time is 1~s, add less than 0.1~m$\Omega$ at 1~s. The TDFN, without a double layer and with the rate constants of \cite{Teodorescu2026}, gives 9.9 to 12.3~m$\Omega$ already at 1~ms and almost no change up to 1~s, a residual of 2.4 to 6.2~m$\Omega$ (Figure~\ref{fig:fast}a). The fixed composition $c^*$ of the exchange current is supported by the same pulses: with the composition-dependent form the residual over the first second of the 1C pulses at 90 and 8~\% SOC is 0.5 to 0.8~m$\Omega$, while with the fixed form it is the same as at 51~\% SOC.

\paragraph{Impedance.} The impedance of the model, computed from its response to a 0.5~A current step, is compared with the measured impedance in Figure~\ref{fig:eis}. Apart from $R_0$ and the two film parameters, the impedance did not enter the identification. Between 100~Hz and 10~mHz its real part is within 0.6~m$\Omega$ of the measurement at 90, 50 and 10~\% SOC (Figure~\ref{fig:eis}a), and its imaginary part within 0.25~m$\Omega$ down to 0.1~Hz (Figure~\ref{fig:eis}b). The DRT of the model has the same three groups as the measurement, near 1~ms, 10~ms and 0.3~s (Figure~\ref{fig:eis}c). The first and the third come from the charging of the two double layers, each through its own electrode, and the second from the cathode surface film, whose two parameters were taken from the measured group. The peaks of the model are narrower than measured. At 0.3~s the modelled distribution is three to four times higher than the measured one (0.80 against 0.22~m$\Omega$ per unit of $\ln\tau$), while integrated from 40~ms to 1~s it carries 1.07~m$\Omega$ against 0.84~m$\Omega$ measured: the model concentrates near 0.3~s a resistance that the cell spreads over a wider range of time constants. Without the film the model had no group near 10~ms and its imaginary part between 0.1 and 100~Hz was twice as far from the measurement (0.12 against 0.06~m$\Omega$ RMS at 50~\% SOC). Two differences remain. Above 100~Hz the measured response is inductive, which the model does not contain. Below 0.1~Hz the imaginary part of the model grows faster than measured, by up to 2.1~m$\Omega$ at 10~mHz and 10~\% SOC: in this range the small-signal response is set by the slow populations and the diffusion in the particles, which the time-domain identification weights less. The impedance of the TDFN is real and flat, 11.1~m$\Omega$ at 50~\% SOC from 10~kHz to 1~Hz, and lies 6.2 to 9.7~m$\Omega$ above the measured real part.

\subsection*{The branch populations: 1~s to hours}
The identification gives $\chi_l=250$ and $\chi_d=160$, so that a population switches its branch after a change of stoichiometry of about 0.4~\% in discharge and 0.6~\% in charge, which takes 17 and 27~s at 1C, and $\beta=1.2$, so that the lithiation branch is 1.4 times stronger at 8~\% than at 50~\% SOC. The amplitudes, identified with the cathode film in place, fall from 25~mV at $\tau=1$~s to 2~mV at 3000~s, with a second group at $10^4$ and $3\times10^4$~s of 2 and 3~mV (Table~\ref{tab:par}). A population saturates when the rate exceeds $1/(\chi\tau_kr_1)$, about 20C for the 1~s population, 0.2C for the 100~s population and C/1000 for the slowest one. The fast group up to 300~s therefore follows the current in proportion only at low rate and saturates progressively above it; the populations at 1000 and 3000~s store polarisation that recovers over the following hour; and the slow group at $10^4$ and $3\times10^4$~s stays on its branch after any current of more than a few minutes and holds most of it through an hour of rest: it carries the hysteresis.

\begin{figure}[t]\centering
\includegraphics[width=\textwidth]{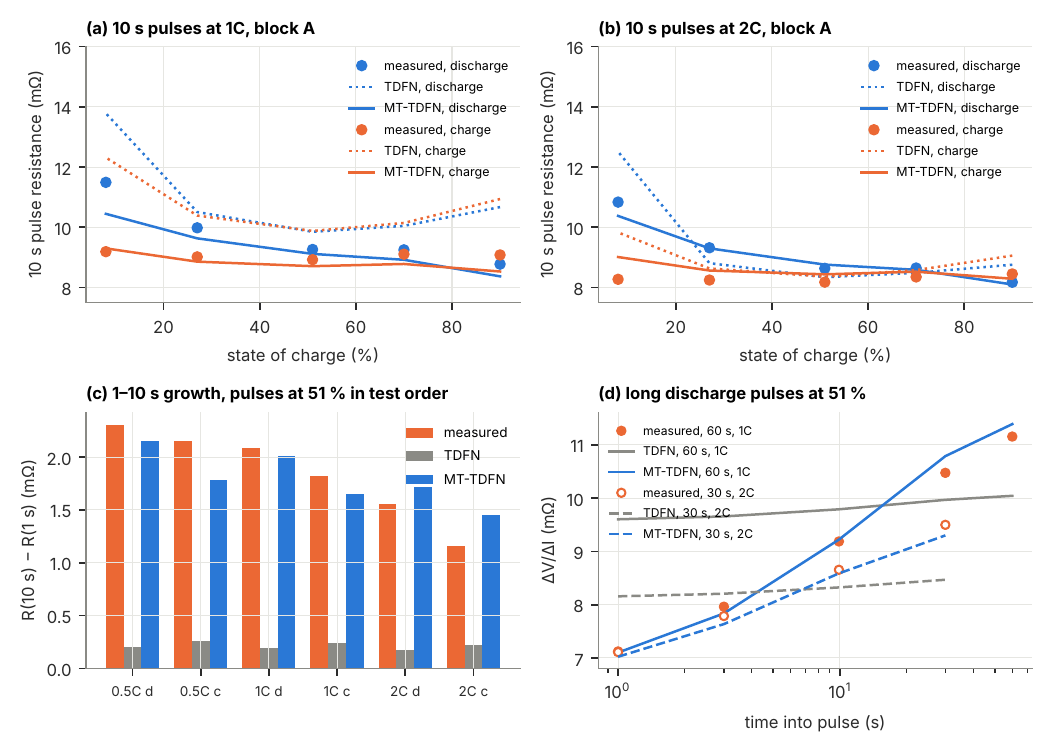}
\caption{Pulses of block A: measured, TDFN of \cite{Teodorescu2026} (dotted, grey bars and grey lines) and MT-TDFN. (a, b) 10~s resistance of the 1C and 2C discharge and charge pulses against the state of charge; the pulses at 8~\% SOC entered no identification of the populations. (c) Growth of the pulse resistance between 1 and 10~s for the six 10~s pulses at 51~\% SOC in test order (d discharge, c charge). (d) $\Delta V/\Delta I$ during the 60~s 1C and 30~s 2C discharge pulses at 51~\%.}
\label{fig:tw}
\end{figure}

\paragraph{Pulses.} The RMS error of the 10~s resistance over the six pulses of each train is 0.42, 0.33, 0.26 and 0.36~m$\Omega$ at 90, 70, 51 and 27~\% SOC, and 0.71~m$\Omega$ at 8~\% SOC; the RMS error of the 1~s resistance is 0.06 to 0.23~m$\Omega$ (Figure~\ref{fig:tw}a, b). The resistance rises toward low SOC in discharge and stays flat in charge, as measured. Three differences remain. At 90~\% SOC four of the six pulses are 0.4 to 0.6~m$\Omega$ low. The 2C charge pulses are 0.2 to 0.3~m$\Omega$ high between 27 and 70~\% SOC, because the growth between 1 and 10~s falls with current less in the model than in the cell (Figure~\ref{fig:tw}c). At 8~\% SOC the discharge pulses are 0.4 to 1.1~m$\Omega$ low and the 2C charge pulse 0.7~m$\Omega$ high; this train lies on the steep end of the voltage curve, where the state of charge set by counting charge is least certain. Pulses that follow a pulse of the same sign are reproduced without any rule for the history, because each population keeps the sign of its last current: the 60~s 1C pulse at 51~\% reaches 9.22, 10.79 and 11.39~m$\Omega$ at 10, 30 and 60~s against 9.19, 10.48 and 11.16~m$\Omega$, and the 30~s 2C pulse that follows it 8.59 and 9.30~m$\Omega$ at 10 and 30~s against 8.66 and 9.50~m$\Omega$ (Figure~\ref{fig:tw}d). The shell does not act in these pulses: it builds only after a sustained discharge. The TDFN errs by 0.94 to 2.99~m$\Omega$ RMS per train at 10~s; its resistance is nearly constant during a pulse, so it is too high at 1~s and, in the long pulses, too low after 30~s (Figure~\ref{fig:tw}d).

\begin{figure}[t]\centering
\includegraphics[width=\textwidth]{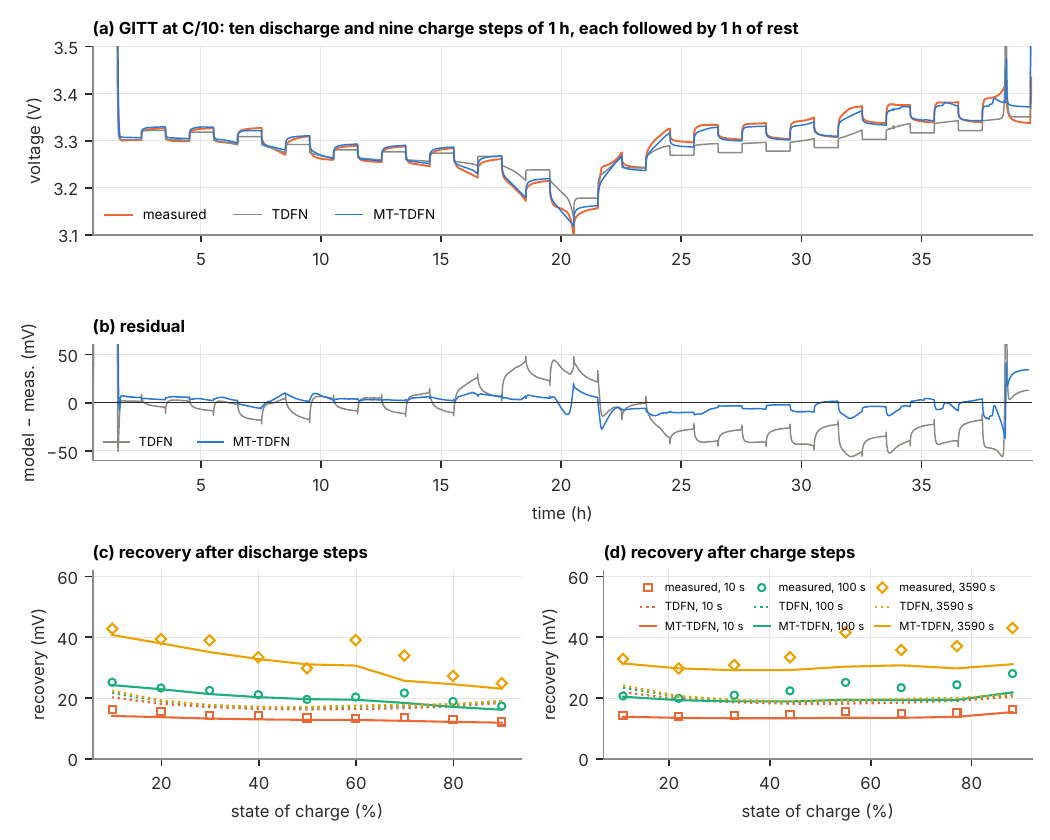}
\caption{The C/10 GITT of block C. (a) Voltage: measured, TDFN of \cite{Teodorescu2026} and MT-TDFN. (b) Residuals. (c, d) Recovery from the end of each step at 10~s, 100~s and 1~h against the state of charge after the step, after discharge and after charge steps: measured (symbols), TDFN (dotted) and MT-TDFN (lines).}
\label{fig:gitt}
\end{figure}

\paragraph{GITT.} Figure~\ref{fig:gitt} shows the 41~h GITT. Over the 17 steps between 1 and 97~\% SOC the voltage after 1~h of rest is reproduced with an RMS error of 4.4~mV (largest error 10.0~mV), and the recovery from the end of each step with RMS errors of 0.5, 1.2, 2.9, 4.3 and 5.7~mV at 1, 10, 100, 1000 and 3590~s, against measured recoveries of 25 to 43~mV after 1~h. The largest remaining errors, 9 to 12~mV too little recovery after 1~h, follow the discharge steps ending at 60 and 70~\% SOC and the charge steps ending at 55 and 88~\% SOC, where the measured recovery rises above that of the neighbouring steps (Figure~\ref{fig:gitt}c, d). These features coincide with the steps of the graphite staging in the cell voltage, an anode effect, while the populations act on the cathode potential. Without populations the TDFN gives the same rest voltage after charge and after discharge steps, 19.3~mV RMS from the measurement (largest error 34.5~mV), and recovers 16.4~mV RMS too little after 1~h.

\subsection*{Discharges to 2.0~V at 1C and 2C}
\begin{figure}[t]\centering
\includegraphics[width=\textwidth]{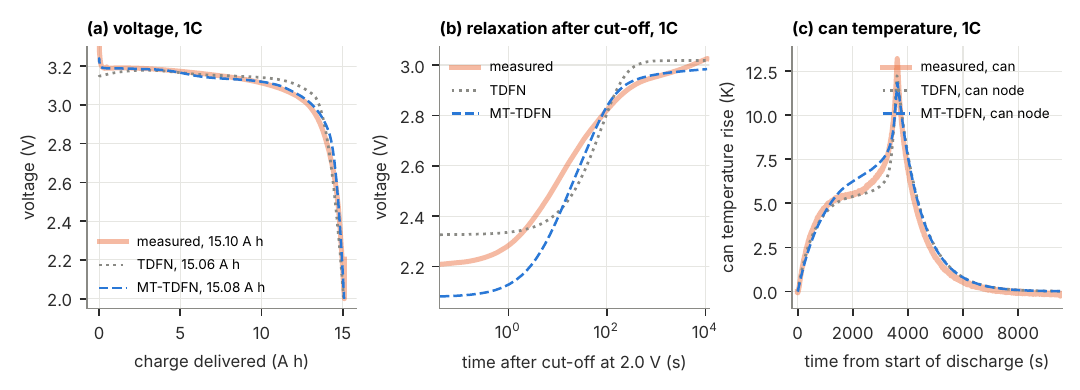}
\caption{Discharge to 2.0~V at 1C from full charge (block B): measured, TDFN of \cite{Teodorescu2026} and MT-TDFN. (a) Voltage against delivered charge; the legend gives the charge delivered to 2.0~V; the measured values in the legends of this figure and Figure~\ref{fig:cc2} are summed from the plotted samples and lie 0.01 to 0.02~A\,h below the tester's charge count used in the text (15.11 and 14.37~A\,h). (b) Voltage after the cut-off, on logarithmic time. (c) Rise of the can temperature during the discharge and the 3~h rest.}
\label{fig:cc}
\end{figure}

\begin{figure}[t]\centering
\includegraphics[width=\textwidth]{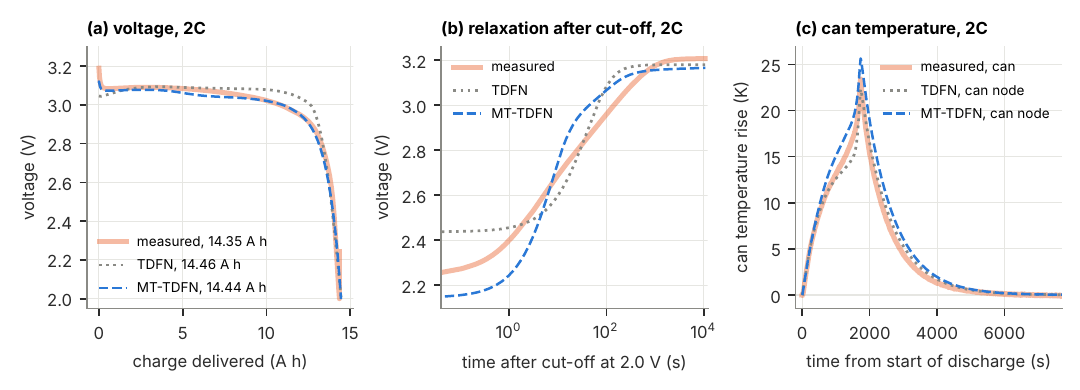}
\caption{Discharge to 2.0~V at 2C, as Figure~\ref{fig:cc}.}
\label{fig:cc2}
\end{figure}

The model delivers 15.08~A\,h at 1C and 14.44~A\,h at 2C, against 15.11 and 14.37~A\,h measured ($-0.2$ and $+0.5$~\%); the capacity lost from 1C to 2C is 0.64~A\,h against 0.74~A\,h measured (Figures~\ref{fig:cc}a and \ref{fig:cc2}a). Up to 12~A\,h the voltage under load is 3~mV low on average at 1C (9.1~mV RMS) and 13~mV low at 2C (16.4~mV RMS); the cathode film adds a steady drop of about 14~mV at 2C, which the kinetics and populations identified with it compensate only in part under sustained current. Over the last 3~A\,h the shell reproduces the gradual fall of the voltage and its dependence on rate: the error stays within 104~mV at 2C up to the cut-off and within 96~mV at 1C, against up to 500~mV without the shell. After the cut-off (Figures~\ref{fig:cc}b and \ref{fig:cc2}b) the model recovers too little in the first 30~s, by up to 157~mV after 1C and by 145~mV at 1~s after 2C, and then too much after 2C, 60 to 142~mV high at 10 to 100~s. After 1C it is within 22~mV from 100~s on, and after both discharges within 42~mV from 1000~s on. The TDFN, whose end-of-lithiation drop was calibrated on the same discharges in \cite{Teodorescu2026}, delivers 15.06 and 14.46~A\,h, as close to the measurement, but its voltage under load up to 12~A\,h is 21.8 and 36.9~mV RMS from the measurement, against 9.1 and 16.4~mV for the MT-TDFN. After the cut-off it recovers 183 and 195~mV too much in the first 0.1~s, because without a double layer its overpotential vanishes at once, and then 117 to 137~mV too little at 10 to 30~s after 1C.

\subsection*{Can temperature}
Because the voltage is measured, the heat released in the cell during a discharge can be computed without any electrochemical model, as $I(U_\mathrm{eq}-V)$ plus the reversible heat $-IT\,\mathrm{d}U_\mathrm{eq}/\mathrm{d}T$. Driving the two-node balance with this heat, the GITT equilibrium voltage, the entropic coefficients and heat capacities of \cite{Teodorescu2026} and $hA$ from the cooling, with all heat released in the roll, reproduces the can temperature with an RMS error of 0.48~K at 1C and 1.01~K at 2C, with peak rises of 12.9 and 24.2~K against 13.2 and 23.4~K measured. A contact heat of 1.34~m$\Omega$ released at the can, as identified for the fixture of \cite{Teodorescu2026}, raises the errors to 0.98 and 3.10~K and is not used here. The thermal part of the model therefore transfers, and its error in the can temperature is the error of the heat it computes, that is, of its voltage under load. Over the discharge and the first hour of rest the RMS error of the can temperature of the MT-TDFN is 0.52~K at 1C and 1.76~K at 2C; its largest difference is at the peak, where the rise is 11.8 and 25.6~K against 13.2 and 23.4~K measured, that is 1.4~K low at 1C and 2.2~K high at 2C (Figures~\ref{fig:cc}c and \ref{fig:cc2}c). For the TDFN the RMS errors are 0.50 and 0.83~K and the peak rises 12.2 and 22.3~K. The 2C peak is over-predicted because the shell releases its heat in the last minutes of the discharge, the 1C peak under-predicted because the model voltage is too high over the same minutes.

\subsection*{The dynamic profile}
\begin{figure}[t]\centering
\includegraphics[width=\textwidth]{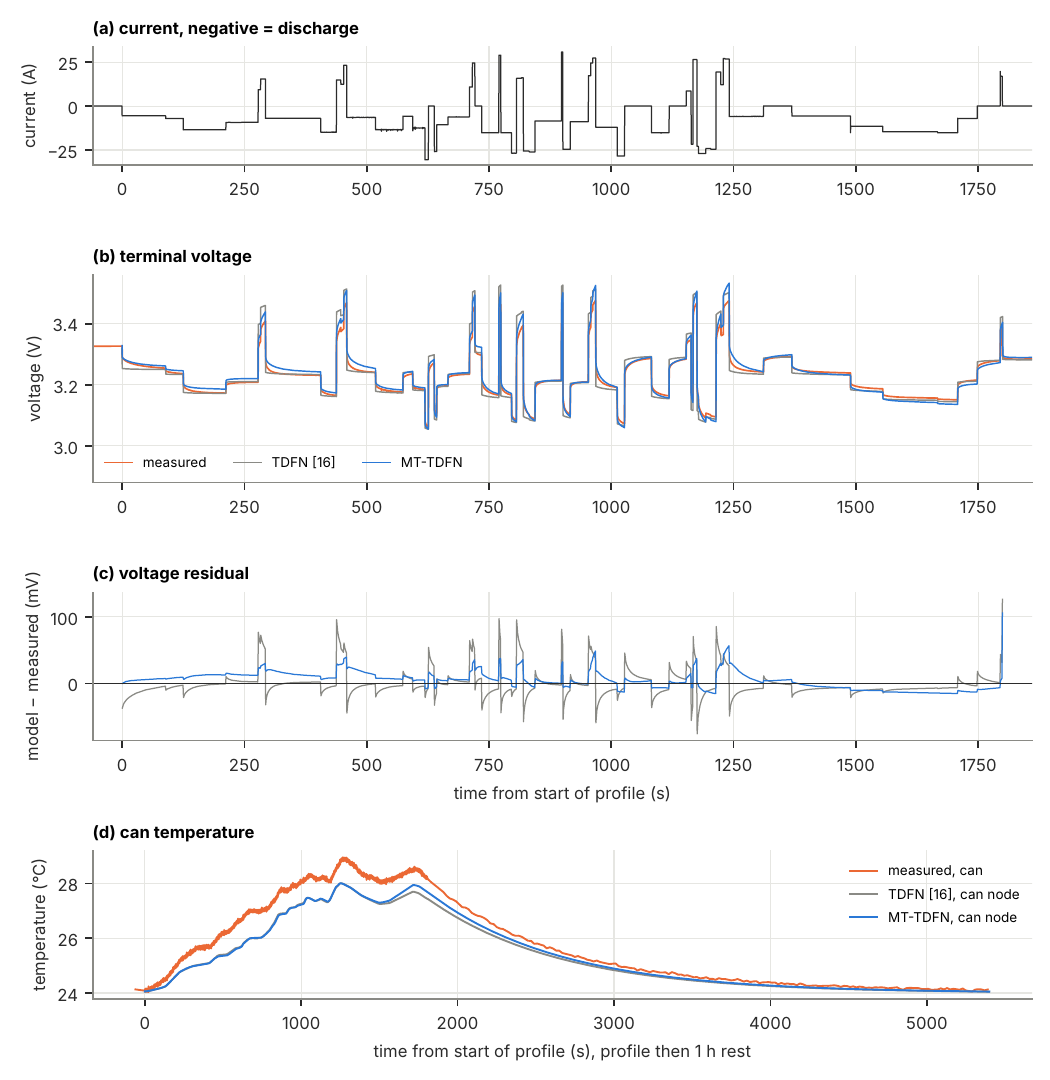}
\caption{Dynamic profile of block D from 80~\% SOC, which entered no identification step: (a) current, (b) voltage, measured, TDFN of \cite{Teodorescu2026} and MT-TDFN, (c) voltage residuals on a 1~s grid during the profile; over the 1~h of rest that follows, the residual of the MT-TDFN is 1.6~mV RMS and is not drawn, (d) can temperature during the profile and the following 1~h rest.}
\label{fig:profile}
\end{figure}
The 30~min profile of block D (Figure~\ref{fig:profile}) entered no identification step. The voltage error is 13.4~mV RMS over the profile, with a mean of $+4.6$~mV and a standard deviation of 12.6~mV. By time since the last current step it is 13.1~mV RMS in the first 0.1~s, 18.4~mV from 0.1 to 1~s, 17.9~mV from 1 to 10~s and 10.6~mV from 10 to 200~s. Over the following 1~h of rest the error is 1.6~mV RMS and 0.2~mV at the end: the slow populations hold the discharge branch after the profile as the cell does. The error scales with the current, as a resistance error does: 11 to 12~mV RMS below 15~A, which covers 80~\% of the profile, 17~mV between 15 and 25~A and 24~mV above 25~A, about 1~m$\Omega$ against a pulse resistance of 9 to 11~m$\Omega$. This is why the residuals here are larger than in the GITT (Figure~\ref{fig:gitt}), whose steps are at 1.5~A, and two to three times the 10~s pulse errors of block A (Figure~\ref{fig:tw}), where every pulse starts from an hour of rest, while in the profile each step starts from the state left by the previous ones. The largest errors on the 1~s grid, up to 57~mV, follow the charge pulses near 1240~s at about 30~A; a single peak of about 100~mV at the last current step lasts about one second and comes from the averaging of the measured voltage over the step. The RMS error of the can temperature is 0.45~K. Its peak of 29.0~$^\circ$C is 1.0~K above both the MT-TDFN and the TDFN, which differ from each other by less than 0.01~K: the difference therefore does not come from the computed voltage or heat, and is attributed to the fixture and to the single probe on the surface of the can (item iv of the possible bias in the data). The shell does not act during the profile, which starts at 80~\% SOC. The TDFN errs by 19.1~mV RMS over the profile, with spikes at every current step where it lacks the double layer, and by 12.8~mV over the rest, ending 15~mV low because it holds no branch; the RMS error of its can temperature is 0.48~K.

\subsection*{Overall evaluation}
The agreement is best judged against the uncertainty of the test itself (Possible bias in the data). Several of the differences above are of that size:
\begin{itemize}\setlength{\itemsep}{0pt}
\item the capacity lost from 1C to 2C, 0.64 against 0.74~A\,h, lies within the 0.1~A\,h by which two tests of the same cell differ;
\item the pulse errors at 90 and 8~\% SOC, up to 0.6 and 1.1~m$\Omega$, lie where the state of charge set by counting charge is least certain and where 1~\% of SOC moves the open-circuit voltage by several millivolts;
\item the 1.0~K under the peak can temperature of the profile is common to both models, so it does not come from the computed heat;
\item the isolated peaks of the profile residual follow from averaging the measured voltage over a current step.
\end{itemize}
Three differences belong to the model and are small in the windows it is meant for. The voltage under a sustained 2C load is 13~mV, or 0.4~\%, low on average, mainly from the cathode film at currents above those of its impedance measurement. The local features of the slow recovery, 9 to 12~mV after some titration steps, follow the staging of the graphite anode. The recovery in the first minutes after a discharge to 2.0~V lies outside the intended use of moderate dynamic loads (Discussion).

Taken together, one parameter set reproduces a commercial 15~A\,h LFP cell from 1~ms to 41~h, with RMS errors of 0.03 to 0.17~m$\Omega$ over the first second after a current step, 0.26 to 0.42~m$\Omega$, or 3 to 4~\%, for the 10~s pulse resistance between 27 and 90~\% SOC, 4.4~mV for the rest voltage after titration and about 0.5~K for the can temperature except at 2C; the impedance, of which only $R_0$ and one group of relaxation times were used, is reproduced within 0.6~m$\Omega$ in its real part, and the delivered charge at 1C and 2C within 0.5~\%. On the dynamic profile, which entered no identification step, the voltage error is 0.4~\% of the cell voltage, 30~\% lower than that of the TDFN, and the following rest ends within 1~mV of the measurement, where the TDFN is 15~mV off. The MT-TDFN thus provides a reference for the dynamic operation of this LFP cell at 25~$^\circ$C, from the interface to the can temperature, within the limits stated in the Discussion.

\FloatBarrier
\section*{Discussion}

\paragraph{Where the model sits.} The MT-TDFN takes from the more detailed and the simpler model classes what the data of this test resolve. At the interface it uses the thin-layer limit of the PNP description: one constant capacitance per electrode with an electroneutral electrolyte, and a resistive surface film at the cathode whose two parameters follow from one group of the impedance, accounts for the response from 1~ms to 1~s at every state of charge and rate tested. The full PNP description adds the dependence of the capacitance on potential and the charging of the diffuse layer below 1~ms, which a cell test sampled at 1~ms does not resolve; it remains the tool where the interface itself is studied, at low temperature or for the solid--electrolyte interphase. For the phase transformation, the particle-state models \cite{Foster2025,Clarke2026,Pichler2026} follow families of particles through their transformation and obtain the hysteresis and its dependence on rate from the thermodynamics of the material. The populations of the MT-TDFN keep only what the terminal voltage shows of this: how much of the electrode sits on each branch, and with what relaxation time. They contain the one-state hysteresis of equivalent circuits \cite{Plett2004} as the limit of one slow population, and resistance--capacitance pairs as the limit of populations far from saturation. The price is that the populations are identified rather than derived: their amplitudes play the role of a distribution of relaxation times, are found in the same way, by regularised least squares, and do not predict the behaviour of a different electrode.

\paragraph{What is derived and what is identified.} The added elements differ in how much of them is physics and how much is identification. The double layer and the surface film are circuit elements of the interface with one and two parameters, read from the fast window, and the fixed-composition exchange current is the plateau limit of an activity-based rate law. The branch populations (E7) are semi-empirical. Their structure has a physical reading: a switching term proportional to the charge passed, which is the one-state hysteresis of Plett \cite{Plett2004} applied to each population and corresponds to particles moving from one branch of a non-monotonic potential to the other \cite{Dreyer2010,Pichler2026}, and a relaxation term for the exchange of lithium between particles at rest. Their content is identified: the relaxation times are a fixed grid and not properties of particle classes, and the ten amplitudes, the two switching constants and the two coefficients of the lithiation branch are found from the titration and the pulses. They describe this electrode and do not predict another one. The shell (E8) is the most empirical element. That it acts under lithiation, in the last part of the discharge, and grows with the rate follows the shrinking-core picture \cite{Srinivasan2004,Safari2011}; its functional form, a power law in stoichiometry and rate with three relaxation times and a memory of the lithiation passed, was chosen to reproduce the measured end of discharge, and its exponents are fitted. It is a closure for the end of discharge of this cell.

\paragraph{Populations of particles and populations of time scales.} The distribution model of Pichler et al.\ \cite{Pichler2026} and the populations of the MT-TDFN address the same problem, the cost of following every particle, from two sides. Both describe the collective behaviour of an LFP electrode without tracking individual particles. In Pichler et al.\ the hysteresis emerges from the evolution of the particle distribution over lithiation levels under a non-monotonic particle potential, and even at open circuit differences in electrochemical potential drive lithium between particles. The MT-TDFN describes hysteresis and relaxation by branch occupancies that switch with the direction of lithiation and relax on prescribed time scales; fitted to full-cell measurements, their amplitudes give a compact description of the voltage response from seconds to hours with ten additional states for the whole cathode. The two are not equivalent: several lithiation classes may contribute to one relaxation mode, and one class to several. One feature of this cell's data agrees with the prediction of Pichler et al.. On the upper plateau the voltage after 1~h of rest rises from 3.3262 to 3.3274~V over the discharge steps ending at 90, 80 and 70~\% SOC, and falls from 3.3391 to 3.3376~V over the charge steps ending at 88 and 99~\%: rest voltages that do not vary monotonically, as Pichler et al.\ predict and observe for an LFP half cell. At about 1~mV the effect is within the range of the graphite staging, so the full cell does not identify its origin; the MT-TDFN, whose branch amplitudes vary monotonically with the stoichiometry, cannot produce it. A distribution of that kind in place of the branch populations, inside the same thermal DFN, with the spread of relaxation times carried by a distribution of particle size or of contact resistance, would replace the identified amplitudes by material parameters and is the natural extension.

\paragraph{The end of discharge.} The steep fall of the voltage at the end of a discharge, and its dependence on rate, are the largest difference between a thermal DFN without the shell and the cell. Lower tortuosity, a slower anode, a cathode diffusivity that falls toward full lithiation and a distribution of cathode particle sizes all moved the capacity at 1C and 2C by about the same amount, or made the end of discharge more abrupt than measured. The resistive shell reproduces both the gradual fall over the last 3~A\,h and most of the extra loss at 2C, and the relaxation of the shell carries part of the recovery in the first minutes after the cut-off. Its form follows the shrinking-core picture \cite{Srinivasan2004,Safari2011}, but its exponents are identified, not derived: the steep dependence on the stoichiometry ($\mu=24$) places it in the last 15~\% of the discharge, and the rate exponent $\nu=2.4$, larger than the value 1 of an ohmic resistance, states that the extra polarisation grows faster than the current. Because it acts only during lithiation and vanishes at low rate, it leaves the charge pulses and the titration unchanged.

\paragraph{Temperature as a test of the model.} The thermal closure test shows that, in this fixture, the two-node balance follows the can temperature with an RMS error of 0.5 to 1.0~K when it is driven by the heat computed from the measured voltage. The error of a model's temperature is therefore the error of its heat, which is set by its voltage under load and by the equilibrium potential to which the heat is referred. An equilibrium potential that is too low and a voltage under load that is too high give the right temperature with the wrong voltage; agreement of temperature alone is not evidence that the electrochemistry is right.

\paragraph{Cost and identification.} With the populations driven by the mean rate of the cathode, the element adds ten states to the electrode, against several unknowns per particle family and control volume in the phase-change models \cite{Foster2025}. Because the populations shift the cathode potential uniformly, the voltage under prescribed current separates into the response of the model without them and a sum that is linear in their amplitudes, so that the ten amplitudes are identified on 54~h of data by one least-squares problem, with the two switching constants and $\beta$ on a grid, rather than by a search over full simulations. The same property makes the element convenient in reduced models for a BMS, where the populations are ten first-order states driven by the current (Appendix~B).

\paragraph{Intended use.} The model is meant as a reference for LFP cells under dynamic load at moderate rates: drive cycles and stationary duties with pulses up to 2C around sustained currents up to 1C, estimation of the state of charge and of the voltage limits where the hysteresis and the slow relaxation matter, estimation of the can temperature, and generation of training data for reduced models. In its compact form (Eq.~\ref{eq:compact}) it has the current as input, the voltage and the can temperature as outputs and a memory of the past current in a few states, so that its residual can serve as the physics loss of a physics-informed neural network \cite{Hassanaly2024,Wang2024pinn}; such a surrogate is expected to evaluate a load profile much faster than the implicit solution. The two applications named in the Introduction, estimation of the state of charge with balancing and detection of micro short circuits from the rest voltage, depend on the hysteresis and on the relaxation over $10^3$ to $10^4$~s, which the populations provide and the thermal DFN lacks. The model is not meant for particle-level design, for sustained high-rate discharge, or for the interface at low temperature, where the particle-state and PNP models remain the appropriate tools.

\paragraph{Limits.} The identification and the validation use one cell at one ambient temperature. A test at other temperatures (block E of the test plan) is left for future work; it is expected to give the temperature dependence of the amplitudes and relaxation times of the populations and of the shell parameters. The relaxation times of the populations are fixed on a grid and their amplitudes are regularised, so their distribution is smooth by construction; its two groups are robust to the penalty, its detailed shape is not. The shell exponents were identified on two discharge rates only. The roll is represented by one repeating unit and two thermal nodes, so differences of temperature and state of charge along the height and radius of the roll, which grow at 2C, are not resolved.

\section*{Conclusions}
The MT-TDFN describes, in one set of equations, the interface, transport and kinetics, the two-phase transformation of the LFP cathode, the end of discharge and the heat of a 4680 cell. Compared with the published model classes it brings the following.
\begin{itemize}
\item \emph{Interface.} A double layer at the thin-layer limit of the Poisson--Nernst--Planck description, with an exchange current independent of the local composition and a resistive surface film at the cathode, follows the first second after a current step with an RMS error of 0.03 to 0.17~m$\Omega$ at every state of charge and rate tested, with separate capacitances for the two electrodes, and reproduces the three groups of relaxation times of the impedance below 1~s; nothing in this window requires the full PNP description.
\item \emph{Phase transformation.} Ten branch populations, a reduced form of the particle-state models that contains the one-state hysteresis of equivalent circuits as a limit, give the hysteresis, a strongly sublinear polarisation, the dependence of a pulse on the previous one and the relaxation from seconds to hours. With different switching constants in charge and discharge, the RMS error is 0.26 to 0.42~m$\Omega$ for the 10~s pulse resistance between 27 and 90~\% SOC (0.71~m$\Omega$ at 8~\%), 4.4~mV for the rest voltage after C/10 titration steps and 5.7~mV for their recovery after 1~h.
\item \emph{End of discharge.} A resistive lithiated shell that forms under sustained lithiation reproduces the gradual fall of the voltage over the last 20~\% of a discharge and most of its dependence on rate; the delivered charge at 1C and 2C is within 0.5~\% of the measurement, and the capacity lost from 1C to 2C is 0.64 against 0.74~A\,h.
\item \emph{Heat and cost.} With the heat referred to the measured equilibrium potential, the RMS error of the can temperature is 0.45 to 0.52~K, except during a 2C discharge (1.8~K), and the peak rise of a 1C discharge is 1.4~K low. The populations add ten smooth states, no time steps, and are identified by linear least squares; a 1C discharge with 3~h of rest takes about 8~min on one processor core. On a dynamic profile that entered no identification step the voltage error is 13.4~mV RMS and the following rest ends within 1~mV; the impedance from 100~Hz to 10~mHz, which entered the identification only through $R_0$ and the two film parameters, is followed within 0.6~m$\Omega$ in its real part.
\item \emph{Gain over the thermal DFN.} Against the TDFN of \cite{Teodorescu2026} in the same fixture, the error over the first second falls from 2.4--6.2 to 0.03--0.17~m$\Omega$, that of the 10~s pulse resistance from 0.9--3.0 to 0.3--0.7~m$\Omega$, that of the rest voltage after titration steps from 19.3 to 4.4~mV and that on the dynamic profile from 19.1 to 13.4~mV. The delivered charge is reproduced equally well by both, and the TDFN follows the can temperature during a 2C discharge more closely.
\end{itemize}
Still missing are the time course of the recovery in the first minutes after a full discharge, part of the rate dependence of the capacity, the features of the graphite anode and the non-monotonic rest voltages on the upper plateau, and the temperature dependence of the populations and of the shell. A distribution of particle states of the kind proposed by Pichler et al.\ \cite{Pichler2026}, inside the same thermal DFN, and a resolution of the roll along its height and radius are the natural extensions.

\section*{Acknowledgments}
This work was supported by the Villum Investigator Smart Battery Project (222860) at Aalborg University.

\emph{Author contributions.} R.~Teodorescu: conceptualisation, methodology, software, formal analysis, validation, visualisation, writing of the original draft, review and editing, supervision, funding acquisition. N.~A.~Weinreich and M.~B.~Bilgin: investigation (experiments), review and editing. W.~Prochazka and F.~Pichler: conceptualisation, review and editing.

\emph{Conflicts of interest.} W.~Prochazka is employed by NXP Semiconductors Austria GmbH \& Co KG and F.~Pichler by Virtual Vehicle Research GmbH. The authors declare no other competing interests.

\emph{Use of AI tools.} An AI assistant (Claude, Anthropic) was used to support the implementation of the model code and of the analysis scripts, the preparation of the figures from the measured and simulated data, and the drafting and editing of the text. No measured data were created or altered by AI tools. The authors reviewed and verified the content and take full responsibility for it.

\section*{Data availability}
The test data of blocks A--D and F, the solver with the double layer, the branch populations and the shell, and the identified parameter set will be released with the repository of \cite{Teodorescu2026} before publication.

\appendix
\section*{Appendix A: the quartic closure}
With $s=r/r_s$ and the volume average over the sphere $\langle f\rangle = 3r_s^{-3}\int_0^{r_s} f\,r^2\,\mathrm{d}r$, the moments of the profile $c_s=a+b\,s^2+d\,s^4$ are $\langle s^2\rangle=3/5$ and $\langle s^4\rangle=3/7$, so that
\begin{equation}
\bar c_s = a+\tfrac35 b+\tfrac37 d,\qquad
\bar q = \langle \partial_r c_s\rangle = \frac{1}{r_s}\left(\tfrac32 b+2d\right),\qquad
c_{se}=a+b+d,\qquad 2b+4d=-\frac{N r_s}{D_s},
\end{equation}
the last from the flux condition $-D_s\partial_r c_s=N$ at $r=r_s$. From the first three, $c_{se}-\bar c_s=\tfrac25 b+\tfrac47 d$, and
\begin{equation}
\frac{35D_s}{r_s}(c_{se}-\bar c_s)-8D_s\bar q=\frac{D_s}{r_s}\left[(14b+20d)-(12b+16d)\right]=\frac{D_s}{r_s}(2b+4d)=-N,
\end{equation}
which is the algebraic relation of (E3) in Table~\ref{tab:eq}. Averaging the diffusion equation over the sphere gives $\mathrm{d}\bar c_s/\mathrm{d}t=-3N/r_s$ exactly. Averaging its radial derivative, with the profile inserted and one integration by parts, gives $\mathrm{d}\bar q/\mathrm{d}t = 30D_s d/r_s^3$; eliminating $b$ and $d$ with the flux condition, $d=-r_s\bar q-3Nr_s/(4D_s)$, gives the first relation of (E3). With $d=0$ the same steps give the parabolic closure of Gu and Wang \cite{GuWang2000}, $c_{se}-\bar c_s=-Nr_s/(5D_s)$, which the quartic closure recovers at constant current.

\section*{Appendix B: populations under piecewise-constant current}
Under a constant mean rate $r_\theta$, (E7) is linear in $m_k$ with the solution
\begin{equation}
m_k(t)=m_{k,\infty}+\big(m_k(t_0)-m_{k,\infty}\big)\,e^{-\lambda_k(t-t_0)},\qquad
\lambda_k=\chi|r_\theta|+\frac{1}{\tau_k},\qquad
m_{k,\infty}=-\frac{\chi\,r_\theta}{\lambda_k},
\end{equation}
so that over a measured current, which is piecewise constant, the occupancies follow from the current alone and in closed form. This is how the regression of the identification computes them, and how a reduced model can carry them at the cost of ten exponentials per step. The steady occupancy $|m_{k,\infty}|=\chi|r_\theta|\tau_k/(1+\chi|r_\theta|\tau_k)$ gives the saturation described in the model section. At rest $m_{k,\infty}=0$ and each population relaxes with its own $\tau_k$. The state at the start of each block is that left by the CC--CV charge to 3.65~V and the 1~h rest that precede it: with this solution from $m_k=0$, the populations with $\tau_k\le300$~s have relaxed ($|m_k|<10^{-5}$), while those at 1000, 3000, $10^4$ and $3\times10^4$~s start at 0.03, 0.30, 0.70 and 0.89 on the delithiation branch.

\end{document}